\documentclass[10pt,a4paper]{article}
\usepackage[T1]{fontenc}
\usepackage{lmodern}
\usepackage[a4paper,hmargin=25mm,top=25mm,bottom=22.5mm,headheight=13pt,headsep=7mm,footskip=10.5mm]{geometry}
\usepackage{amsmath,amssymb,bm}
\usepackage{graphicx,xcolor}
\usepackage{ragged2e}
\usepackage{algorithm,algpseudocode}
\usepackage{microtype}
\usepackage{caption}
\usepackage{titlesec}
\usepackage{fancyhdr}
\usepackage{placeins,needspace}
\usepackage{hyperref}

\definecolor{linkink}{HTML}{144F78}
\definecolor{headerink}{HTML}{485560}
\hypersetup{colorlinks=true,allcolors=linkink,bookmarksnumbered=true,
  pdftitle={Covariance of photon-counting CT under paralyzable pulse pileup: Count--count and count--integral correlations and their implications for spectral imaging},
  pdfauthor={Yukang Song, Hao Zhou, Yifan Deng, Zhi Deng, Hewei Gao},
  pdfkeywords={photon-counting CT, pulse pileup effects, covariance model, integrating--counting hybrid readout, material decomposition}}
\algrenewcommand\algorithmicrequire{\textbf{Input:}}
\algrenewcommand\algorithmicensure{\textbf{Output:}}
\titleformat{\section}{\large\bfseries\raggedright}{\thesection.}{.55em}{}
\titleformat{\subsection}{\normalsize\bfseries\raggedright}{\thesubsection}{.65em}{}
\titleformat{\subsubsection}{\normalsize\itshape\raggedright}{\thesubsubsection}{.65em}{}
\titlespacing*{\section}{0pt}{2.7ex plus .5ex minus .3ex}{1.15ex}
\titlespacing*{\subsection}{0pt}{2.2ex plus .4ex minus .3ex}{.85ex}
\titlespacing*{\subsubsection}{0pt}{1.8ex plus .3ex minus .2ex}{.75ex}
\title{Covariance of photon-counting CT under paralyzable pulse pileup: Count--count and count--integral correlations and their implications for spectral imaging}
\author{Yukang Song$^{1,2}$, Hao Zhou$^{1,2}$, Yifan Deng$^{1,2}$, Zhi Deng$^{1,2}$ and Hewei Gao$^{1,2,*}$}
\date{}
\makeatletter
\renewcommand{\maketitle}{%
  \thispagestyle{plain}
  \begin{center}
    {\fontsize{17}{20.5}\selectfont\bfseries\@title\par}
    \vspace{12pt}
    {\large\@author\par}
    \vspace{7pt}
    {\small $^1$ Department of Engineering Physics, Tsinghua University, Beijing, 100084, People's Republic of China\par
     $^2$ National Engineering Research Center of Dangerous Articles and Explosives Detection Technologies\par}
    \vspace{4pt}
    {\small $^*$Corresponding author: \href{mailto:hwgao@tsinghua.edu.cn}{hwgao@tsinghua.edu.cn}\par}
  \end{center}}
\makeatother
\renewenvironment{abstract}{%
  \par\smallskip
  \begin{list}{}{\setlength{\leftmargin}{1em}\setlength{\rightmargin}{1em}
    \setlength{\topsep}{0pt}\setlength{\parsep}{0pt}}
  \item\relax
  {\centering\bfseries Abstract\par}\smallskip\normalsize\ignorespaces
}{\par\end{list}}
\newcommand{\ack}[1]{\section*{Acknowledgments}#1}
\begin{document}
\maketitle

\pdfbookmark[1]{Abstract}{abstract}
\begin{abstract}
\justifying
\setlength{\emergencystretch}{2em}
\setlength{\parindent}{0pt}
\setlength{\parskip}{0.5\baselineskip}
\textit{Purpose.}
Pulse pileup effects (PPEs) change measurement means and covariance in photon-counting computed tomography (CT), affecting spectral imaging performance. Existing covariance models for counting-only and integrating--counting hybrid detectors with paralyzable-like behavior remain limited when pulse shape and residual signals are considered. This work aims to develop a covariance model for these detectors and apply it to spectral imaging performance analysis.

\textit{Methods.}
A unified analytical model for multithreshold count--count and count--integral covariances is derived from marked Poisson shot noise with threshold-upcrossing counting. Through Palm conditioning and Slivnyak's theorem, the signal is decomposed into selected photon contributions and a background retaining the original signal's statistical behavior. Upcrossing probabilities and energy-weighted expectations are evaluated considering the earlier photon's residual pulse and combined using the Campbell--Mecke equations to obtain the covariances. The model is proved to be consistent with classical paralyzable dead-time statistics under simplifying assumptions and is validated against Monte Carlo simulations, no-pileup limits and covariance measurements from a hybrid detector prototype. Our model is applied to assess spectral imaging performance of photon-counting detector architectures with and without an energy-integrating channel, providing noise-free and unbiased evaluations compared with Monte Carlo simulations and independent-Poisson models. Model-derived detection correlations and propagated variances characterize the noise behavior during material decomposition under PPEs.

\textit{Main results.}
The covariance model agreed with Monte Carlo results across a broad count-rate range, with relative differences of 0.14--0.75\%, and reproduced overall covariance trends measured with the hybrid detector prototype. The model revealed that paralyzable PPEs generally increased the ratio of hybrid to counting-only basis-material variance, with weakened count--integral correlation contributing to the hybrid's larger increase in basis-material noise, enabling analysis of both readout performance and the role of detection correlations under PPEs.

\textit{Significance.}
The model enables analytically characterizing photon-counting CT spectral imaging performance, particularly evaluations involving detection correlations under paralyzable PPEs.

\end{abstract}

\medskip
{\leftskip=1em\rightskip=1em\small\noindent\textbf{Keywords:} photon-counting CT, pulse pileup effects, covariance model, integrating--counting hybrid readout, material decomposition\par}

\section{Introduction}

Photon-counting CT (PCCT) represents a major advance in spectral imaging and has attracted extensive research interest in recent years \cite{Tang2023,Danielsson2021}. Unlike the energy-integrating detectors used in conventional spectral CT, photon-counting detectors (PCDs) record individual photons and sort them into multiple energy bins \cite{Tang2023}. Their smaller pixels improve spatial resolution, while appropriately chosen energy thresholds reject electronic noise counts, enabling improved signal-to-noise performance and lower-dose imaging \cite{Tang2023,Danielsson2021}. The energy-resolved measurements can also provide improved material discrimination and quantitative K-edge imaging \cite{Tang2023}.

PPEs remain a major challenge for PCCT at the high photon fluence rates encountered in clinical CT \cite{Morovati2025}. When photons arrive within the finite response time of the readout electronics, their pulses overlap, causing count losses and distortion of the recorded energy spectrum \cite{Taguchi2010,Cho2013,Sharma2024}. Experimental studies have shown that pileup can also alter the spatial response of charge-summing detectors \cite{Ji2021}. PPEs also change the mean and covariance of energy-resolved counts, affecting spectral imaging performance \cite{Wang2011,Gronberg2018,Yang2025}. To characterize noise relationships between energy channels, covariance-aware metrics have been proposed to complement single-channel contrast-to-noise ratio (CNR) in spectral CT performance assessment \cite{Rajagopal2024}.

Detector counting behavior under PPEs is commonly described in terms of paralyzable and nonparalyzable responses \cite{HsiehPelc2014}. Paralyzable-like behavior can arise when overlapping pulses keep the signal above a discriminator threshold and suppress new upcrossings \cite{Danielsson2021}. ChromAIX shows a measured count-rate response close to a paralyzable model \cite{Steadman2011}, while Medipix3 exhibits a count-rate turnover in charge summing mode \cite{Ballabriga2011}. Beyond counting-only detectors, integrating--counting hybrid architectures have attracted growing research interest \cite{Kruger2008,Treb2023,WangASIC2022,HPIX2026}. Their counting channels can also exhibit paralyzable-like behavior, as in CIX \cite{Kruger2008} and the simultaneous photon-counting and energy-integrating readouts developed by Wang \textit{et al} \cite{WangASIC2022} and Ran \textit{et al} \cite{HPIX2026}.

Existing models for readouts with paralyzable-like counting behavior remain limited in describing the covariance of threshold counts while retaining pulse shape and residual-signal effects. Yu and Fessler derived exact mean and variance expressions under classical dead-time models \cite{Yu2000}, but their scalar count formulation does not resolve energy dependence. Energy-resolved covariance models have addressed idealized nonparalyzable delta-pulse counts \cite{Wang2011}, nonparalyzable counts with nonzero pulse length \cite{Gronberg2018}, and seminonparalyzable behavior with dead-time retriggering \cite{Yang2025}. Their counting rules differ from those of paralyzable-like threshold-crossing readouts. Roessl \textit{et al} drew on Fourier level-crossing theory \cite{Bierme2012} to predict mean threshold counts from the overlapping pulse waveform \cite{Roessl2016}. This formulation retains the overlapping waveform in the mean response, but does not provide the count variances and cross-covariances needed for basis-material noise analysis.

For integrating--counting architectures, the count--integral covariance is also central to spectral imaging. Roessl \textit{et al} showed that positive count--integral correlations can reduce basis-material noise \cite{RoesslCorr2007}. Their subsequent idealized, no-pileup CIX comparison found lower basis-image noise than two-bin photon counting, illustrating how these correlations can favour the integrating--counting hybrid \cite{RoesslCIX2011}. Alvarez derived count--integral covariance and material-decomposition bounds under an idealized nonparalyzable delta-pulse model \cite{Alvarez2014}. Whether energy integration retains an advantage over an additional counting threshold under paralyzable PPEs cannot be established from the idealized CIX comparison alone. Addressing this question requires a covariance model that is able to describe how pulse overlap changes count variances, count--count covariance and count--integral covariance under the same pulse and counting assumptions.

However, unfortunately the analytical covariance remains insufficiently described for architectures with paralyzable-like counting behavior when finite pulse shape and residual signals are retained. In this work, we develop an analytical covariance model for counting-only and integrating--counting hybrid detectors with paralyzable-like counting behavior, and apply it to spectral imaging performance analysis. The main contributions are summarized as follows:
\begingroup
\renewcommand{\labelenumi}{(\arabic{enumi})}
\setlength{\emergencystretch}{1em}
\setlength{\topsep}{0.15\baselineskip}
\begin{enumerate}
\setlength{\itemsep}{0.15\baselineskip}
\setlength{\parsep}{0pt}
\item We develop a unified covariance model for paralyzable-like counting and integrating--counting hybrid detector architectures, in which count--count and count--integral covariances are derived using Palm conditioning, Slivnyak's theorem and the Campbell--Mecke equations, with pulse shape and residual signals retained.
\item We prove that the model is consistent with the classical paralyzable dead-time statistical model under simplifying assumptions and validate it against Monte Carlo simulations across a wide range of incident photon rates and by examining limiting cases without pileup. It is further compared with covariance measurements from a hybrid detector prototype over a range of incident count rates.
\item We apply the covariance model to assess the spectral imaging performance of counting-only and integrating--counting hybrid architectures under PPEs. Detection correlations and propagated variances are computed and used to explain how PPEs affect basis-material noise.
\end{enumerate}
\endgroup

The remainder of this paper is organized as follows. Section~2 presents the covariance model, its applications and the study settings. Section~3 reports model validation through simulations, limiting cases and prototype measurements, followed by spectral imaging performance and readout correlation analyses. Section~4 discusses complementary findings, model limitations and future directions. Section~5 concludes the paper.

\section{Methods}

\subsection{Modeling of integrating--counting hybrid readouts in PCCT under PPEs}

\begin{figure}[!htbp]
  \centering
  \includegraphics[width=0.85\linewidth]{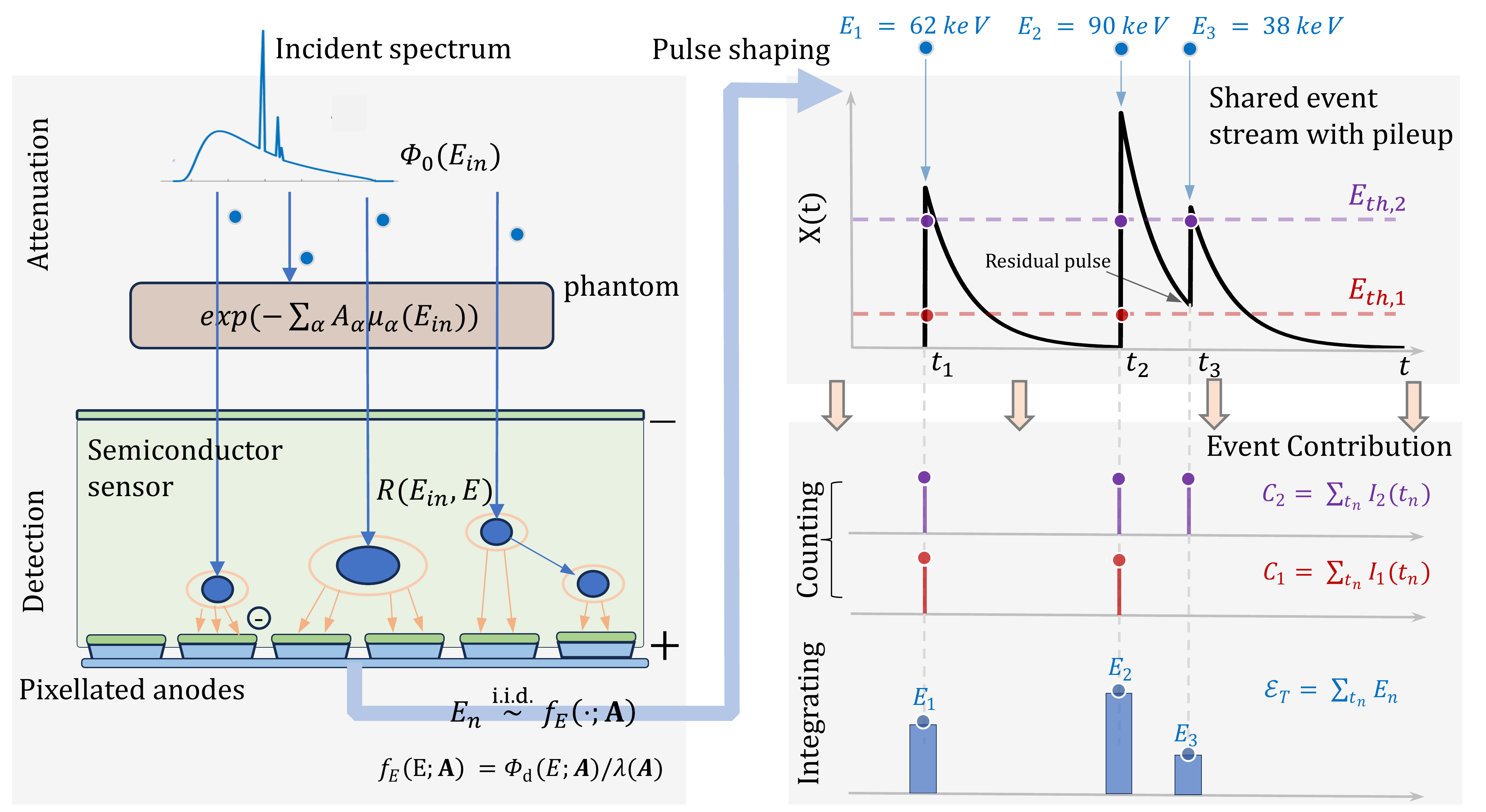}
  \caption{Illustrations of photon detection, pulse pileup and integrating--counting hybrid readouts in a PCD. Left: after object attenuation, photons deposit energy in the semiconductor, generating charge that is collected by the pixelated anodes. The energy response $R(E_{\mathrm{in}},E)$ maps incident photon energy to the energy-equivalent collected charge $E$, with the resulting distribution $f_E$. Right: pulse shaping produces energy-equivalent pulses $E_n g(t-t_n)$ whose superposition forms the shot-noise waveform $X(t)$ and models pileup. Threshold counting records upward crossings of each threshold, while the linear energy-integrating readout sums the energy marks from the same arrivals. In the illustrated sequence, the residual signal before the third arrival remains above the lower threshold but below the upper threshold. The third arrival therefore contributes only to the upper-threshold count, giving $C_1=2$ and $C_2=3$, while all three marks contribute to $\mathcal E_T$.}
  \label{fig:readoutmodel}
\end{figure}

Figure~\ref{fig:readoutmodel} summarizes the modeled signal formation and integrating--counting hybrid readouts in a single PCCT detector pixel. For a specific detector pixel and a certain view, after object attenuations and energy deposition, the spectrum of the recorded signal can be expressed as
\begin{equation}
 \Phi_{\mathrm d}(E)=
 \int \Phi_0(E_{\mathrm{in}})\exp\left[-\sum_{\alpha=1}^{N_A}A_\alpha\mu_\alpha(E_{\mathrm{in}})\right]
 R(E_{\mathrm{in}},E)\,\mathrm dE_{\mathrm{in}} ,
 \label{eq:detectedSpectrum}
\end{equation}
where $\Phi_0(E_{\mathrm{in}})$ is the incident spectrum of that pixel at energy $E_{\mathrm{in}}$; the vector $\bm A=(A_1,\ldots,A_{N_A})$ contains the line integrals of $N_A$ basis materials, with $\mu_\alpha$ the linear attenuation coefficient of material $\alpha$; and the kernel $R(E_{\mathrm{in}},E)$ describes the single-photon energy response by giving the distribution of the energy-equivalent signal $E$ associated with the charge collected by the pixel for a photon of incident energy $E_{\mathrm{in}}$. The response $R(E_{\mathrm{in}},E)$ accounts principally for K-fluorescence escape, which reduces local energy deposition, and charge sharing, which distributes the generated charge among neighbouring pixels \cite{Danielsson2021,Steadman2011,Ballabriga2011}. Thus $\Phi_{\mathrm d}$ gives the detected-event rate per unit response energy.

Within each acquisition time window $T$, we assume a stationary waveform with constant source spectrum, energy response and material line integrals $\bm A$, neglecting start-up transients. Here, $T$ denotes the acquisition time of one projection view. Under these assumptions, events arrive at times $t_n$ according to a stationary Poisson process with rate $\lambda=\int \Phi_{\mathrm d}(E)\,\mathrm dE$. For a continuous spectrum, their energy marks follow
\begin{equation}
 \mathcal P_E(\mathrm dE)=f_E(E)\,\mathrm dE, \qquad
 f_E(E)=\frac{\Phi_{\mathrm d}(E)}{\lambda}.
\end{equation}
\[
 E_n\stackrel{\mathrm{i.i.d.}}{\sim}f_E .
\]
Here, $\mathcal P_E$ is the probability distribution of the energy mark, $f_E$ its density, and $E_n$ the mark of the $n$th arrival. The marks are independent and identically distributed, and independent of the arrival times. Discrete energy components are included as point masses in $\mathcal P_E$. These arrivals and marks define a marked Poisson point process.

Within the linear range of the counting electronics, an isolated event produces a baseline-subtracted pulse height $U_n=G E_n$ \cite{Yang2025,Steadman2011}. The fixed conversion gain $G$ has units of signal amplitude per unit energy. Pulse pileup is modeled by superposing these pulses. For a normalized pulse kernel $g$, the electrical waveform is $\widetilde X(t)=\sum_{n:t_n<t}U_n g(t-t_n)$. Dividing by $G$ gives the energy-equivalent stationary shot-noise process
\begin{equation}
 X(t)=\frac{\widetilde X(t)}{G}
 =\sum_{n:t_n<t} E_n g(t-t_n).
 \label{eq:shotnoise}
\end{equation}
Here $t$ is time, and $g(s)$ is the dimensionless pulse shape at delay $s$ after an arrival. This shot-noise model retains residual signals from earlier arrivals, which add to the pulse generated by each new arrival. The kernel $R$ determines the energy marks, while the pulse shape and arrival sequence determine their temporal overlap. We assume a causal, fast-rise monopolar pulse with $g(0^+)=1$, where $0^+$ denotes the instant just after arrival, and post-arrival evolution without secondary upcrossings. With an instantaneous positive jump at each arrival, the upcrossing rule and count over an acquisition of duration $T$ are
\begin{equation}
 I_i(t_n)=\mathbf{1}\!\left\{X(t_n^-)<E_{\mathrm{th},i}
 \leq X(t_n^-)+E_n\right\},
 \qquad
 C_i=\sum_{t_n\in[0,T]}I_i(t_n).
 \label{eq:indicator}
\end{equation}
The index $i$ labels the thresholds, and $E_{\mathrm{th},i}$ is the $i$th discriminator level expressed in energy units, hereafter called the energy threshold. The quantity $X(t_n^-)$ is the signal immediately before the $n$th arrival. The indicator $\mathbf 1\{\cdot\}$ equals one when its condition holds and zero otherwise; $I_i(t_n)$ therefore identifies an upcrossing, and $C_i$ is the total count at threshold $i$. With a finite pulse rise time, the signal can continue to rise after an arrival and cross a threshold even if no further photon arrives. Counting such delayed crossings requires tracking the waveform between arrivals, beyond the arrival-time rule in equation~(\ref{eq:indicator}).

The energy-integrating channel measures the total charge from the same arrivals. Within its linear range and neglecting acquisition-window edge effects, its calibrated energy-integration output is
\begin{equation}
 \mathcal E_T=\sum_{t_n\in[0,T]}E_n.
 \label{eq:integratedobservable}
\end{equation}
The energy-integration output $\mathcal E_T$ is the accumulated charge over $[0,T]$, calibrated in energy units. We use count--integral covariance to denote the covariance between a threshold count and this output. The two readouts share the energy response $R(E_{\mathrm{in}},E)$ and the resulting energy marks. Counting depends on the crossings of the superposed waveform; energy integration sums the marks even when the pulses overlap.

Without pileup, $C_i$ counts arrivals with $E\geq E_{\mathrm{th},i}$, and differences $C_i-C_{i+1}$ between successively higher thresholds give counts in nonoverlapping energy bins. Under pileup, crossings at different thresholds need not form nested sets of arrivals, so these differences need not be nonnegative. We therefore formulate the covariance in terms of threshold counts.

\subsection{Count--count covariance model}
\label{sec:countstatistics}

\begin{figure}[!t]
 \centering
 \includegraphics[width=\linewidth]{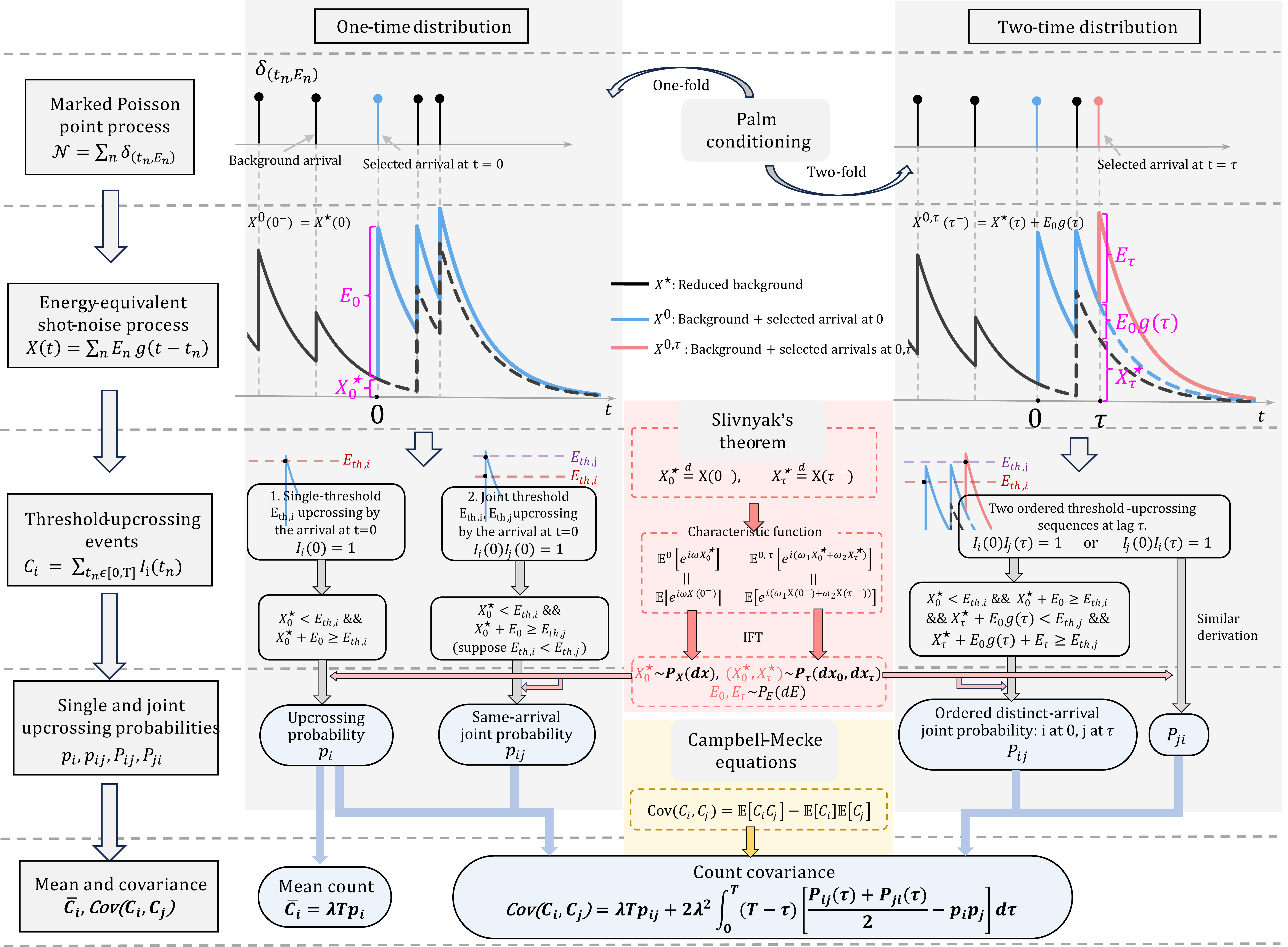}
 \caption{Palm construction of count--count covariance under pileup. Marked photon arrivals generate a shot-noise waveform whose upcrossings define the recorded counts. One-fold Palm conditioning yields the single-threshold probability $p_i$ and the probability $p_{ij}$ that one arrival crosses both thresholds. Two-fold conditioning yields the joint upcrossing probabilities $P_{ij}(\tau)$ and $P_{ji}(\tau)$ for two distinct arrivals in the two threshold orders; other background arrivals may occur between the selected arrivals. Slivnyak's theorem permits the reduced-background distributions $\mathcal P_X$ and $\mathcal P_\tau$ to be obtained from the original shot-noise characteristic functions by Fourier inversion, interpreted in the probability-measure sense. The earlier selected photon contributes the explicit residual $E_0g(\tau)$ to the later pre-arrival state. Campbell--Mecke equations combine the resulting probabilities into the mean and finite-window covariance.}
 \label{fig:covarianceconstruction}
\end{figure}

The covariance between two threshold counts is obtained by subtracting the product of their means from the second moment $\mathbb E[C_iC_j]$; appendix~\ref{app:countcovariance} gives this identity and its derivation under the marked Poisson model. The construction is summarized in figure~\ref{fig:covarianceconstruction}. Expanding $C_iC_j$ separates contributions from the same arrival and from distinct arrivals. These require upcrossing probabilities for a single arrival and joint upcrossing probabilities for two distinct arrivals, evaluated from the one-time and two-time background distributions, respectively. Palm conditioning selects the arrivals involved in each contribution; Slivnyak's theorem states that removing those selected arrivals leaves a Poisson background with the original law \cite{DaleyVereJones2008,LastPenrose2017}. The corresponding upcrossing probabilities can therefore be evaluated from the background distributions and then combined through the Campbell--Mecke equations to obtain the count means and covariance.

\subsubsection{Upcrossing probabilities for a single arrival}

To evaluate upcrossing probabilities for a single arrival, one-fold Palm conditioning selects an arrival at 0 with pre-arrival state $X^0(0^-)=X_0^\star$, where $X_0^\star$ is generated by the reduced background and is independent of the selected mark $E_0$. Slivnyak's theorem gives $X_0^\star\overset{\mathrm d}{=}X(0^-)$. The background-amplitude distribution $\mathcal P_X$ describes the residual signal amplitude generated by the remaining arrivals immediately before the selected arrival. The one-time characteristic function is
\begin{equation}
 \Psi_X(\omega)=
 \exp\left\{\lambda\int_0^\infty
 \left[\varphi_E\!\left(\omega g(s)\right)-1\right]\mathrm ds\right\},
 \label{eq:onepointcf}
\end{equation}
where $\varphi_E$ is the characteristic function of a single arrival's energy mark. For a continuous detected-energy spectrum,
\begin{equation}
 \varphi_E(\omega)=\mathbb E[e^{i\omega E}]
 =\int e^{i\omega E}f_E(E)\,\mathrm dE
 =\frac{1}{\lambda}\int e^{i\omega E}\Phi_{\mathrm d}(E)\,\mathrm dE.
 \label{eq:energymarkcf}
\end{equation}
Thus $\Phi_{\mathrm d}$ enters the background distribution through both the arrival rate $\lambda$ and the energy-mark characteristic function $\varphi_E$. The characteristic function $\Psi_X$ specifies the background distribution $\mathcal P_X$. We use the notation $\mathcal P_X(\mathrm dx)$ to allow for point masses. For example, finite-duration pulses can leave exactly zero residual amplitude with nonzero probability (appendix~\ref{app:distributioncomponents}). When a density exists, $\mathcal P_X(\mathrm dx)=f_X(x)\,\mathrm dx$. Define the upper-tail probability $Q_E(z)=\Pr(E\geq z)$, the probability that an arrival's energy mark is at least $z$. For a continuous detected-energy spectrum,
\begin{equation}
 Q_E(z)=\Pr(E\geq z)
 =\int_z^\infty f_E(E)\,\mathrm dE
 =\frac{1}{\lambda}\int_z^\infty
 \Phi_{\mathrm d}(E)\,\mathrm dE.
 \label{eq:energysurvival}
\end{equation}
For discrete energy components, $Q_E(z)=\int_{[z,\infty)}\mathcal P_E(\mathrm dE)$ includes any probability mass exactly at $z$.

Let $p_i$ be the probability that a selected arrival produces a count at threshold $i$. If the pre-arrival residual amplitude is $x$, a count requires both $x<E_{\mathrm{th},i}$ and an energy mark $E\geq E_{\mathrm{th},i}-x$, so that the arrival raises the signal across the threshold. Defining $a_i(x,E)=\mathbf 1\{x<E_{\mathrm{th},i}\leq x+E\}$, independence of the selected mark and the reduced background gives
\begin{align}
 p_i\equiv\mathbb E^0[I_i]
 &={}\int a_i(x,E)\,\mathcal P_X(\mathrm dx)\mathcal P_E(\mathrm dE)\notag\\
 &={}\int \mathbf{1}\{x<E_{\mathrm{th},i}\}\,
 Q_E(E_{\mathrm{th},i}-x)\,\mathcal P_X(\mathrm dx),\notag\\
 \overline C_i&={}\lambda T p_i.
 \label{eq:meancount}
\end{align}
Here $\mathbb E^0$ denotes expectation under conditioning on the selected arrival at time 0. The mean count is thus the expected number of arrivals, $\lambda T$, multiplied by the probability $p_i$ that an arrival produces a count. Under the instantaneous-rise monopolar-pulse assumptions stated above, this mean-count expression is mathematically equivalent to the Fourier level-crossing formula of Roessl \textit{et al} \cite{Roessl2016}, who applied the level-crossing result of Bierm\'e and Desolneux \cite{Bierme2012}. The present derivation evaluates the recording probability by conditioning on a selected arrival, providing the upcrossing probability for a single arrival needed for the mean count and covariance.

For a single selected arrival, define the probability of that arrival crossing both thresholds
\begin{equation}
 p_{ij}\equiv\mathbb E^0[I_iI_j]
 =\int \mathbf 1\{x<E_{\mathrm{th},\min}\}
 Q_E(E_{\mathrm{th},\max}-x)\,\mathcal P_X(\mathrm dx),
 \label{eq:sameevent}
\end{equation}
where $E_{\mathrm{th},\min}=\min(E_{\mathrm{th},i},E_{\mathrm{th},j})$ and $E_{\mathrm{th},\max}=\max(E_{\mathrm{th},i},E_{\mathrm{th},j})$. In particular, $p_{ii}=p_i$.

\subsubsection{Joint upcrossing probabilities for two distinct arrivals}

To evaluate joint upcrossing probabilities for two distinct arrivals at 0 and $\tau>0$, let $X_0^\star$ and $X_\tau^\star$ be the states generated by the reduced Poisson background with both selected arrivals excluded. Slivnyak's theorem identifies the distribution of this background pair under two-fold Palm conditioning with its ordinary stationary distribution:
\[
 (X_0^\star,X_\tau^\star)\overset{\mathrm d}{=}(X(0^-),X(\tau^-)),
 \qquad (X_0^\star,X_\tau^\star)\sim \mathcal P_\tau.
\]
The selected marks $E_0,E_\tau\sim \mathcal P_E$ are independent of each other and of this background pair. Its two-variable characteristic function is
\begin{align}
 \Psi_\tau(\omega_1,\omega_2)=\exp\Bigg\{&\lambda\int_0^\infty
 \left[\varphi_E\!\left(\omega_1g(s)+\omega_2g(s+\tau)\right)-1\right]\mathrm ds\notag\\
 &+\lambda\int_0^\tau
 \left[\varphi_E\!\left(\omega_2g(s)\right)-1\right]\mathrm ds\Bigg\},
 \label{eq:twopointcf}
\end{align}
where the first integral represents reduced-background arrivals before time 0 and the second represents reduced-background arrivals between the two selected arrivals. The characteristic function determines the two-time distribution $\mathcal P_\tau$; when this distribution is absolutely continuous, density-based Fourier inversion gives $f_\tau(x_0,x_\tau)$. At the first selected arrival, causality together with Slivnyak's theorem gives $X^{0,\tau}(0^-)\overset{\mathrm d}{=}X^0(0^-)$, so both have the one-time distribution $\mathcal P_X$; the superscripts retain the one-fold and two-fold Palm conditioning contexts.

The first selected arrival contributes the explicit residual $E_0g(\tau)$ to the actual pre-arrival state seen by the second, giving the joint upcrossing probability for the selected pair
\begin{equation}
 P_{ij}(\tau)=\int a_i(x_0,E_0)
 a_j\!\left(x_\tau+E_0g(\tau),E_\tau\right)
 \,\mathcal P_\tau(\mathrm dx_0,\mathrm dx_\tau)
 \mathcal P_E(\mathrm dE_0)\mathcal P_E(\mathrm dE_\tau).
 \label{eq:orderedcorrelation}
\end{equation}
This decomposition assigns the first selected arrival exactly once: it is excluded from the reduced Poisson background and enters the actual pre-arrival state at the later arrival through $E_0g(\tau)$.

Equivalently, $P_{ij}(\tau)=\mathbb E^{0,\tau}[I_i(0)I_j(\tau)]$ is the joint probability that the earlier arrival produces an upcrossing at threshold $i$ and the later arrival produces one at threshold $j$. Reversing the threshold order gives $P_{ji}(\tau)$.

\subsubsection{Count--count covariance in terms of upcrossing probabilities}

The Campbell--Mecke equations combine the probabilities $p_i$, $p_{ij}$ and $P_{ij}(\tau)$ obtained above to give the finite-window covariance:
\begin{equation}
 \operatorname{Cov}(C_i,C_j)
 = \lambda T\,p_{ij}
 +2\lambda^2\int_0^T(T-\tau)
 \left[\frac{P_{ij}(\tau)+P_{ji}(\tau)}{2}-p_ip_j\right]\mathrm d\tau .
 \label{eq:countcov}
\end{equation}
The total covariance is the sum of the same-arrival term and the temporally correlated distinct-arrival term, with $P_{ij}(\tau)$ and $P_{ji}(\tau)$ accounting for the two threshold orders. This completes the construction shown in figure~\ref{fig:covarianceconstruction}. Appendix~\ref{app:palm} presents the covariance derivation using Palm conditioning, Slivnyak's theorem and the Campbell--Mecke identities. Appendix~\ref{app:deadtime} establishes analytical consistency with the classical paralyzable dead-time model.

\Needspace{5\baselineskip}
\subsection{Count--integral covariance model}

\begin{figure}[!htb]
 \centering
 \includegraphics[width=0.80\linewidth]{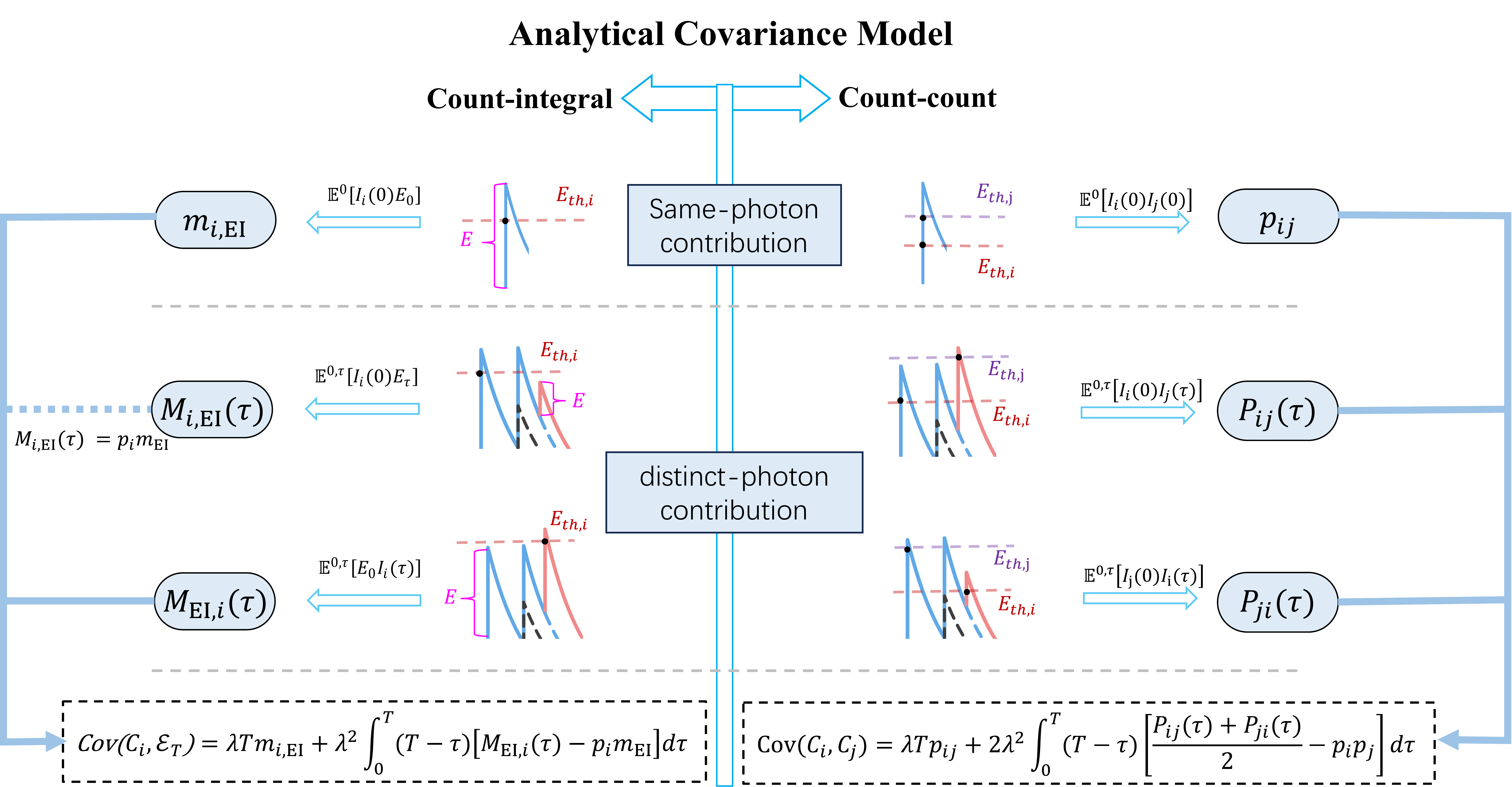}
 \caption{Correspondence between count--count and count--integral covariance under pileup. The right and left sides show count--count probabilities and their energy-weighted count--integral counterparts, respectively. Replacing one count indicator by the corresponding arrival's energy mark pairs the same-arrival quantities $p_{ij}$ and $m_{i,\mathrm{EI}}$, and the ordered distinct-arrival quantities $P_{ij}(\tau)$ and $P_{ji}(\tau)$ with $M_{i,\mathrm{EI}}(\tau)$ and $M_{\mathrm{EI},i}(\tau)$. Causality gives $M_{i,\mathrm{EI}}(\tau)=p_i m_{\mathrm{EI}}$, so this temporal order cancels after centering; the earlier energy-marked arrival can still influence a later count through its residual pulse. The bottom expressions combine the corresponding contributions into the finite-window covariances.}
 \label{fig:countintegralconstruction}
\end{figure}

Figure~\ref{fig:countintegralconstruction} illustrates the correspondence between count--count and count--integral covariance under the shared marked-Poisson model. Replacing one threshold-upcrossing indicator in section~\ref{sec:countstatistics} with the corresponding arrival's energy mark turns the upcrossing probabilities into energy-weighted moments. The covariance is then obtained by combining the same-arrival and distinct-arrival contributions using the same Palm-conditioning and Campbell--Mecke framework.

We use the background distributions and upcrossing indicator $a_i(x,E)$ defined in section~\ref{sec:countstatistics}. For the two-arrival terms, the selected arrivals occur at 0 and $\tau>0$. With $\mathrm{EI}$ denoting the energy-integrating channel, the energy-weighted moments needed for the covariance are
\begin{equation}
 \begin{gathered}
 m_{\mathrm{EI}}\equiv\mathbb E[E]=\int E\,\mathcal P_E(\mathrm dE),\\[3pt]
 m_{i,\mathrm{EI}}\equiv\mathbb E^0[I_i(0)E_0]
 =\int E\,a_i(x,E)\,\mathcal P_X(\mathrm dx)\mathcal P_E(\mathrm dE),\\[3pt]
 M_{i,\mathrm{EI}}(\tau)\equiv\mathbb E^{0,\tau}[I_i(0)E_\tau],
 \qquad
 M_{\mathrm{EI},i}(\tau)\equiv\mathbb E^{0,\tau}[E_0I_i(\tau)].
 \end{gathered}
 \label{eq:mixedmoments}
\end{equation}
The mean energy contribution to the integrating channel per arrival is $m_{\mathrm{EI}}$. Here $m_{i,\mathrm{EI}}$ is the same-arrival count--energy moment, while $M_{i,\mathrm{EI}}(\tau)$ and $M_{\mathrm{EI},i}(\tau)$ are the ordered distinct-arrival moments; all have units of energy. These correspond to $p_{ij}$, $P_{ij}(\tau)$ and $P_{ji}(\tau)$ in section~\ref{sec:countstatistics}, respectively, with the threshold-$j$ indicator replaced by the energy mark. The subscripts follow chronological order: $M_{i,\mathrm{EI}}$ pairs an earlier count decision with a later energy contribution, whereas $M_{\mathrm{EI},i}$ pairs an earlier energy contribution with a later count decision. Causality makes the later energy mark independent of the earlier threshold decision, so
\begin{equation}
 M_{i,\mathrm{EI}}(\tau)=p_i m_{\mathrm{EI}}.
 \label{eq:futurefactorization}
\end{equation}
For the reverse order, the earlier energy-marked arrival leaves a residual $E_0g(\tau)$ in the state seen by the later count decision:
\begin{equation}
 M_{\mathrm{EI},i}(\tau)
 =\int E_0\,a_i\!\left(x_\tau+E_0g(\tau),E_\tau\right)
 \,\mathcal P_\tau(\mathrm dx_0,\mathrm dx_\tau)\mathcal P_E(\mathrm dE_0)\mathcal P_E(\mathrm dE_\tau).
 \label{eq:pastmixedmoment}
\end{equation}
Apart from acquisition-edge corrections, the finite-window covariance is
\begin{align}
 \operatorname{Cov}(C_i,\mathcal E_T)&=
 \lambda Tm_{i,\mathrm{EI}}+2\lambda^2\int_0^T(T-\tau)
 \left[\frac{M_{i,\mathrm{EI}}(\tau)+M_{\mathrm{EI},i}(\tau)}{2}-p_i m_{\mathrm{EI}}\right]\mathrm d\tau\notag\\
 ={}&\lambda Tm_{i,\mathrm{EI}}
 +\lambda^2\int_0^T(T-\tau)
 \left[M_{\mathrm{EI},i}(\tau)-p_i m_{\mathrm{EI}}\right]\mathrm d\tau .
 \label{eq:countintegralcov}
\end{align}
Thus, just as in equation~(\ref{eq:countcov}), the covariance contains a same-arrival contribution and a centered distinct-arrival contribution. Only the earlier energy-marked arrival affects the later count decision through its residual pulse. Appendix~\ref{app:countintegral} gives the Campbell--Mecke derivation.

For completeness, within the linear range of the calibrated energy-integrating channel and neglecting acquisition-window edge effects, the energy-integration output has mean and variance
\begin{equation}
 \mathbb E[\mathcal E_T]=\lambda Tm_{\mathrm{EI}},
 \qquad
 \operatorname{Var}(\mathcal E_T)=\lambda T\,\mathbb E[E^2].
 \label{eq:intmoments}
\end{equation}
Here $\mathbb E[E^2]=\int E^2\,\mathcal P_E(\mathrm dE)$ is the second moment of the energy mark. These moments are unchanged by pulse overlap under the linear model. Independent additive noise from the energy-integrating electronics contributes its calibrated variance; if it is independent of the counting channel, it does not change the count--integral covariance.

Algorithm~\ref{alg:readoutstatistics} summarizes the calculation from the incident spectrum and rate to the readout means and covariance matrix. The incident photon rate $\lambda_0$ sets the normalization of the source spectrum; after attenuation and the energy response, $\lambda$ is the arrival rate entering the pulse model. The recorded count rate at threshold $i$ is instead $\lambda p_i$.

\begin{algorithm}[!htbp]
\caption{Calculation of readout means and covariance under pulse pileup}
\label{alg:readoutstatistics}
\small
\begin{algorithmic}[1]
\Require Normalized incident spectrum $s_0$ and photon rate $\lambda_0$; material line integrals $\bm A$ and attenuation coefficients $\mu_\alpha$; energy response $R$; pulse shape $g$; thresholds $\{E_{\mathrm{th},i}\}_{i=1}^{K}$; acquisition time $T$.
\Ensure Mean vector $\overline{\bm y}$ and covariance matrix $\bm\Sigma$ for $\bm y=(\mathcal E_T,C_1,\ldots,C_K)^{\mathsf T}$.
\Statex All threshold indices $i,j$ range from $1$ to $K$.
\State $\Phi_0\gets\lambda_0s_0$.
\State Compute $\Phi_{\mathrm d}$ using (\ref{eq:detectedSpectrum}).
\State $\lambda\gets\int\Phi_{\mathrm d}(E)\,\mathrm dE$; normalize $\Phi_{\mathrm d}$ to obtain $\mathcal P_E$.
\State Compute $\varphi_E$ using (\ref{eq:energymarkcf}) and the energy moments $m_{\mathrm{EI}}=\mathbb E[E]$ and $\mathbb E[E^2]$.
\State Compute $\Psi_X$ using (\ref{eq:onepointcf}) and obtain $\mathcal P_X$ by Fourier inversion.
\State Compute $p_i$, $p_{ij}$ and $m_{i,\mathrm{EI}}$ using (\ref{eq:meancount}), (\ref{eq:sameevent}) and (\ref{eq:mixedmoments}).
\State Choose lag nodes $\{\tau_\ell\}_{\ell=1}^{L}$ in $(0,T)$ for numerical integration.
\For{$\ell=1,\ldots,L$}
  \State Compute $\Psi_{\tau_\ell}$ using (\ref{eq:twopointcf}) and obtain $\mathcal P_{\tau_\ell}$ by Fourier inversion.
  \State Compute $P_{ij}(\tau_\ell)$ using (\ref{eq:orderedcorrelation}) for all ordered threshold pairs $(i,j)$.
  \State Compute $M_{\mathrm{EI},i}(\tau_\ell)$ using (\ref{eq:pastmixedmoment}) for each threshold $i$.
\EndFor
\State $\overline{\bm y}\gets\lambda T(m_{\mathrm{EI}},p_1,\ldots,p_K)^{\mathsf T}$.
\State $[\bm\Sigma_{CC}]_{ij}\gets\operatorname{Cov}(C_i,C_j)$ using (\ref{eq:countcov}) and numerical lag integration.
\State $c_i\gets\operatorname{Cov}(C_i,\mathcal E_T)$ using the second equality of (\ref{eq:countintegralcov}) and numerical lag integration.
\State $\sigma_{\mathrm{EI}}^2\gets\lambda T\,\mathbb E[E^2]$ using (\ref{eq:intmoments}).
\State $\bm c\gets(c_1,\ldots,c_K)^{\mathsf T}$; $\displaystyle\bm\Sigma\gets\begin{pmatrix}\sigma_{\mathrm{EI}}^2&\bm c^{\mathsf T}\\\bm c&\bm\Sigma_{CC}\end{pmatrix}$.
\State \Return $\overline{\bm y},\bm\Sigma$.
\end{algorithmic}
\end{algorithm}

\subsection{Implications of the covariance model: imaging performance analysis and energy threshold optimization}
\label{sec:covarianceapplications}
\label{sec:performanceanalysis}

\begin{figure}[!t]
\centering
\includegraphics[width=0.85\linewidth]{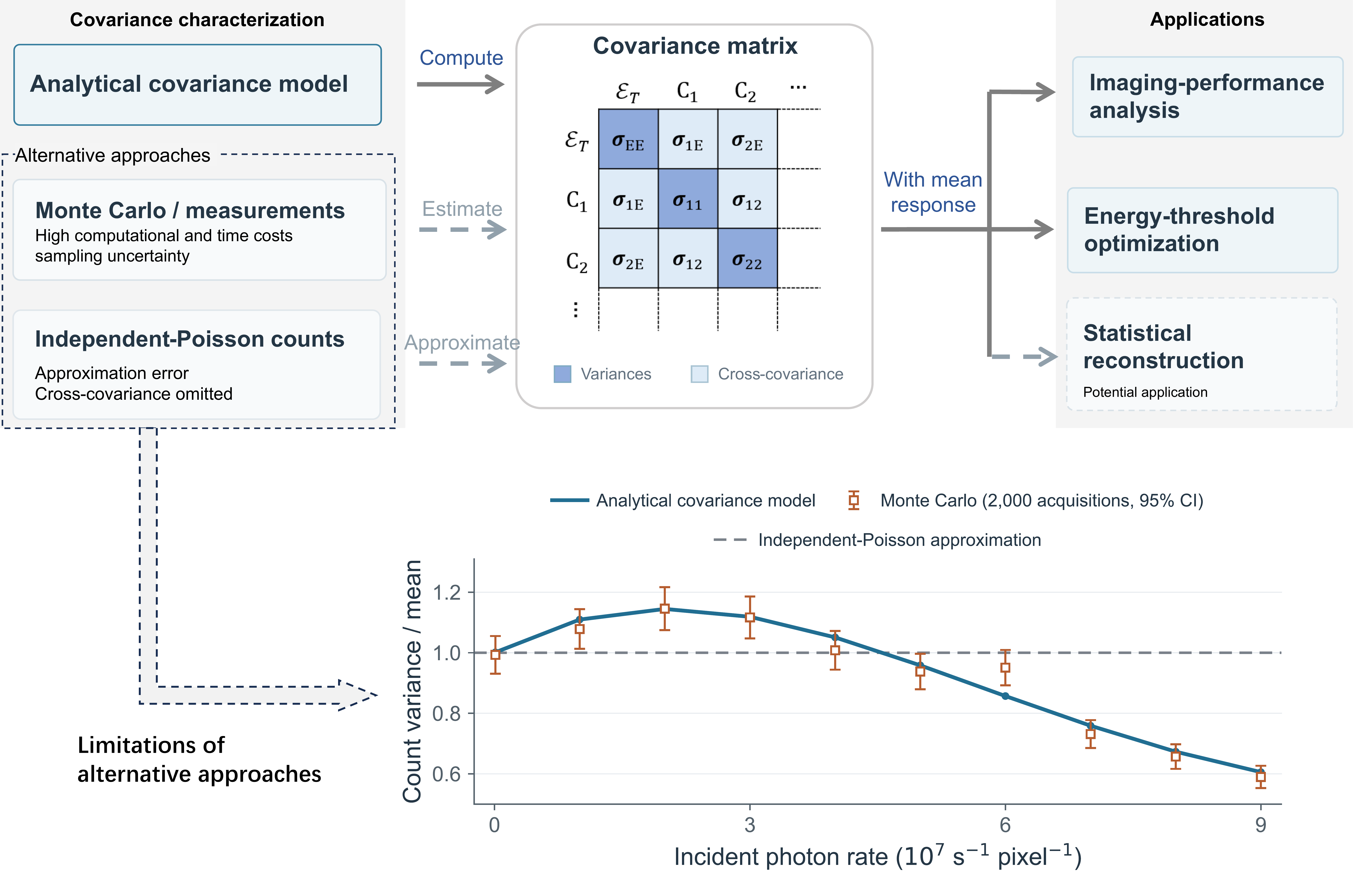}
\caption{Covariance characterization and its implications. Analytical readout variances and cross-covariances enable imaging performance analysis, energy threshold optimization and potential statistical reconstruction. The variance-to-mean example compares the analytical model (blue), Monte Carlo estimates with pointwise approximate 95\% bootstrap intervals (orange), and an independent-Poisson approximation (grey dashed). The simulation settings are given in section~\ref{sec:montecarlovalidation}.}
\label{fig:covariancerole}
\end{figure}

The analytical covariance model enables imaging performance analysis and energy threshold optimization, and may inform statistical reconstruction with correlated readout noise (figure~\ref{fig:covariancerole}). Two alternatives are an independent-Poisson approximation and sample covariance estimated from repeated acquisitions. The former fixes count variances to their means and omits cross-channel covariance, whereas the latter retains correlations but carries sampling error. Figure~\ref{fig:covariancerole} illustrates the departures from Poisson statistics and the sampling uncertainty of Monte Carlo estimates. The analytical model computes rate-dependent variances and cross-covariances directly from the pulse model. The applications below use these statistics to compare readout performance under PPEs and interpret how detection correlations contribute to material noise. Threshold optimization provides an additional example of using the model for readout design.

\subsubsection{Spectral imaging performance analysis of the two readout architectures}

The analytical mean and covariance model is applied to assess spectral imaging performance through local estimation of two basis-material line integrals. Here, basis-material noise denotes statistical fluctuations in the estimated basis-material line integrals. The detector readout considered here provides threshold counts and the energy-integration output from the same pulse stream. Let $\bm C_K=(C_1,\ldots,C_K)^\mathsf T$ denote the common $K$-threshold counting vector, and let $C_*$ denote a count recorded at one additional threshold. We form two equal-dimensional analysis vectors from these simultaneously available observables:
\begin{equation}
 \bm y_{K,\mathcal E}=
 \begin{bmatrix}\bm C_K\\ \mathcal E_T\end{bmatrix},
 \qquad
 \bm y_{K+1}=
 \begin{bmatrix}\bm C_K\\ C_*\end{bmatrix}.
 \label{eq:measurementconfigurations}
\end{equation}
The first retains energy integration as the added observable; the second uses one additional threshold count. Comparing their variance bounds at equal dimension and under identical incident conditions evaluates the information supplied by integration relative to an additional counting channel. The formulation applies to arbitrary $K$.

For the performance analysis, we assume that the measurement vector $\bm y$ is approximately multivariate Gaussian:
\begin{equation}
 \bm y\overset{\mathrm{approx.}}{\sim}\mathcal N\!\left(\overline{\bm y}(\bm A),\bm\Sigma(\bm A)\right).
\end{equation}
Under this assumption, the Fisher information matrix is
\begin{equation}
 F_{\alpha\beta}=
 \left(\frac{\partial\overline{\bm y}}{\partial A_\alpha}\right)^\mathsf{T}
 \bm\Sigma^{-1}
 \left(\frac{\partial\overline{\bm y}}{\partial A_\beta}\right)
 +\frac{1}{2}\operatorname{tr}\left[
 \bm\Sigma^{-1}\frac{\partial\bm\Sigma}{\partial A_\alpha}
 \bm\Sigma^{-1}\frac{\partial\bm\Sigma}{\partial A_\beta}
 \right].
 \label{eq:fisher}
\end{equation}
Both terms are retained in the Gaussian-approximation Cram\'er--Rao lower bounds (CRLBs). Under the usual regularity conditions, the variance of a locally unbiased estimate of $A_\alpha$ is bounded by \cite{RoesslHerrmann2009}
\begin{equation}
 \operatorname{Var}(\widehat A_\alpha)
 \geq \mathrm{CRLB}_\alpha
 \equiv [\bm F^{-1}]_{\alpha\alpha},
 \label{eq:materialcrlb}
\end{equation}
provided that $\bm F$ is nonsingular.

We compare the integrating--counting hybrid and counting-only configurations in equation~(\ref{eq:measurementconfigurations}) using the CRLB ratio for each material:
\begin{equation}
 R_\alpha=
 \frac{\mathrm{CRLB}_{\alpha,\mathrm{hybrid}}}
 {\mathrm{CRLB}_{\alpha,\mathrm{counting\text{-}only}}}
 =\frac{[\bm F_{\mathrm{hybrid}}^{-1}]_{\alpha\alpha}}
 {[\bm F_{\mathrm{counting\text{-}only}}^{-1}]_{\alpha\alpha}}.
 \label{eq:materialcrlbratio}
\end{equation}
A ratio $R_\alpha<1$ indicates a lower variance bound for the hybrid configuration, whereas $R_\alpha>1$ favours the counting-only configuration. A ratio of one indicates equal bounds.

\Needspace{5\baselineskip}
\subsubsection{Energy threshold optimization}
\label{sec:thresholdoptimization}

For a candidate threshold vector $\bm\theta$, the analytical model provides $\overline{\bm y}(\bm A;\bm\theta)$ and $\bm\Sigma(\bm A;\bm\theta)$. Substituting these quantities and their material derivatives into equation~(\ref{eq:fisher}) gives $\bm F(\bm A;\bm\theta)$ and hence the joint uncertainty measure $B(\bm A;\bm\theta)=\sqrt{\det\bm F^{-1}(\bm A;\bm\theta)}$. At a fixed confidence level, $B$ is proportional to the area of the local Gaussian uncertainty ellipse for the two basis-material estimates. As an example of threshold optimization, we minimize its average logarithm over a set of material points:
\begin{equation}
 L_D(\bm\theta)=\frac{1}{|\mathcal G_{\mathrm{select}}|}
 \sum_{\bm A\in\mathcal G_{\mathrm{select}}}
 \log\!\left[\frac{\sqrt{\det\bm F^{-1}(\bm A;\bm\theta)}}{B_{\mathrm{ref}}}\right],
 \label{eq:thresholdobjective}
\end{equation}
where $\mathcal G_{\mathrm{select}}$ contains equally weighted material points and the fixed reference $B_{\mathrm{ref}}$ makes the logarithm dimensionless without affecting the selected thresholds. Thresholds are chosen from the admissible combinations to minimize $L_D$, or equivalently the geometric mean of the uncertainty-ellipse areas across the selection points. The determinant criterion illustrates one use of the covariance model for threshold optimization; the same model also supports other objectives based on analytical readout statistics, including material-specific CRLBs. In this work, the optimization is used to select the independently optimized threshold sets for the comparisons in section~\ref{sec:discussion} and figure~\ref{fig:resultsoverview}.

\subsubsection{Noise propagation in material decomposition}
\label{sec:addedinformation}

For two materials estimated from two readout channels with nonsingular $\bm J$, a local linearization maps measurement fluctuations to fluctuations in the basis-material estimates through $\bm G=\bm J^{-1}$, where $\bm J=\partial\overline{\bm y}/\partial\bm A^{\mathsf T}$ is the mean-sensitivity matrix. Each coefficient $G_{\alpha j}$ specifies the effect of channel $j$ on the estimate of material $\alpha$. Combining $\bm G$ with the full readout covariance gives $\bm V_{\rm lin}=\bm G\bm\Sigma\bm G^{\mathsf T}$ \cite{RoesslCorr2007,RoesslCIX2011}. This relation propagates the pileup-dependent variances and correlations to material noise through the mean sensitivities. For each material estimate, the propagated variance can be written as
\begin{equation}
 [\bm V_{\rm lin}]_{\alpha\alpha}=
 \underbrace{G_{\alpha1}^{2}\Sigma_{11}}_{\text{first-channel term}}+
 \underbrace{G_{\alpha2}^{2}\Sigma_{22}}_{\text{second-channel term}}+
 \underbrace{2G_{\alpha1}G_{\alpha2}\Sigma_{12}}_{\text{covariance term}}.
 \label{eq:materialnoisecontributions}
\end{equation}
The first two terms are the marginal channel-noise contributions. The third is the covariance contribution, which is negative for positively correlated channels with opposite signs of the propagation coefficients. To connect detection correlation to the remaining basis-material variance $V_\alpha=[\bm V_{\rm lin}]_{\alpha\alpha}$, define $\rho=\Sigma_{12}/\sqrt{\Sigma_{11}\Sigma_{22}}$ and the propagated noise amplitudes $\sigma_{\alpha j}=|G_{\alpha j}|\sqrt{\Sigma_{jj}}$. For $G_{\alpha1}G_{\alpha2}<0$, equation~(\ref{eq:materialnoisecontributions}) becomes
\begin{equation}
\begin{aligned}
 V_\alpha
 &=\sigma_{\alpha1}^{2}+\sigma_{\alpha2}^{2}-2\rho\sigma_{\alpha1}\sigma_{\alpha2}\\
 &=\underbrace{(\sigma_{\alpha1}-\sigma_{\alpha2})^{2}}_{D_\alpha}
   +\underbrace{2(1-\rho)\sigma_{\alpha1}\sigma_{\alpha2}}_{L_\alpha}.
\end{aligned}
\label{eq:materialnoisedecomposition}
\end{equation}
Equation~(\ref{eq:materialnoisedecomposition}) rewrites this propagated variance as two nonnegative contributions. The amplitude-mismatch term $D_\alpha$ is the variance remaining at perfect positive correlation for the current propagated amplitudes; $L_\alpha$ is the additional variance associated with imperfect correlation, weighted by their product. These terms describe the same propagated noise and are not independent noise sources. Because $L_\alpha$ depends on the amplitudes as well as $\rho$, its change cannot be attributed to correlation alone.

For nonsingular $\bm J$, $\bm V_{\rm lin}=(\bm J^{\mathsf T}\bm\Sigma^{-1}\bm J)^{-1}$, corresponding to the inverse of the first term in equation~(\ref{eq:fisher}); the full Gaussian CRLBs retain the additional covariance-derivative term. The decomposition is therefore used as an interpretive diagnostic for the propagated variance.

\subsection{Validation and experimental setup}
\label{sec:numericalsettings}

\subsubsection{Common setting and no-pileup reference}

\label{sec:detectorimplementation}

\begin{figure}[!htb]
\centering
\includegraphics[width=0.90\linewidth]{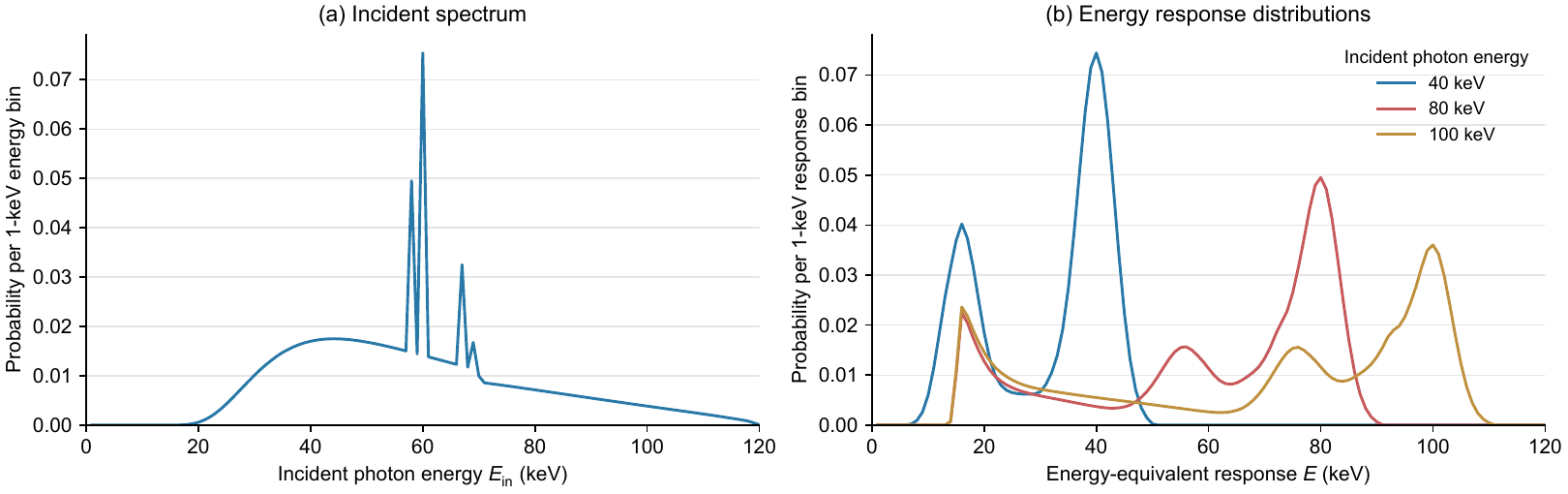}
\caption{Source spectrum and nonideal energy response used in the numerical studies. (a) The 120-keV incident spectrum, shown as probability per 1-keV energy bin. (b) Energy response distributions for incident photon energies of 40, 80 and 100 keV, shown as probability per 1-keV response bin. The spectrum and each response distribution are normalized to sum to one.}
\label{fig:detectorresponse}
\end{figure}

The Monte Carlo validation and spectral imaging performance analysis use the following common settings. We use a 120-keV source spectrum sampled at 1-keV intervals (figure~\ref{fig:detectorresponse}(a)). The pulse shape is $g(t)=\exp(-t/\tau_g)\mathbf 1\{t\geq0\}$ with $\tau_g=10$ ns: each arrival produces an instantaneous rise followed by exponential decay. The energy-integrating channel sums the energy marks without saturation. Basis-material attenuation coefficients are obtained from the National Institute of Standards and Technology (NIST) database and interpolated onto the source energy grid. These common inputs are combined with two energy-response conditions described next.

We evaluate ideal and nonideal energy responses as the two detector conditions for the pileup comparisons, with each condition considered both with and without pulse overlap. The ideal energy response assumes that each photon produces a pixel signal corresponding to its full incident energy, so $E=E_{\mathrm{in}}$ and $R(E_{\mathrm{in}},E)=\delta(E-E_{\mathrm{in}})$ in equation~(\ref{eq:detectedSpectrum}). On the discrete energy grid, this is an identity matrix. The nonideal energy response uses an energy response matrix derived from particle-transport Monte Carlo simulations of a cadmium telluride (CdTe) detector. For a given incident energy, the response can be distributed over several energy bins because the charge collected by the pixel does not always correspond to the full incident energy. In particular, fluorescence escape and charge sharing can produce responses at lower energies. Each row of the matrix corresponds to one incident energy and is normalized to sum to one; its entries give the probabilities of the energy-equivalent responses used as arrival marks. These same marks determine both the pulse amplitudes in the counting channel and the contributions to the energy-integrating channel. Figure~\ref{fig:detectorresponse}(b) shows the nonideal energy response distributions at three incident photon energies.

The no-pileup reference treats arrivals independently, using the same source spectrum, energy response and object attenuation as the corresponding pileup calculation. Readout channels remain correlated because the same arrival can contribute to several channels. In this compound-Poisson reference, all channels are weighted sums of the same marked arrivals. With $w_I(E)=E$ and $w_i(E)=\mathbf{1}\{E\geq E_{\mathrm{th},i}\}$,
\begin{equation}
 \overline y_a=T\int w_a(E)\Phi_{\mathrm d}(E;\bm A)\,\mathrm dE,
 \qquad
 \Sigma_{ab}=T\int w_a(E)w_b(E)\Phi_{\mathrm d}(E;\bm A)\,\mathrm dE.
 \label{eq:weightedpoisson}
\end{equation}
Consequently, $\operatorname{Var}(C_i)=\overline C_i$,
$\operatorname{Cov}(C_i,C_j)=\overline C_{\max(i,j)}$ for thresholds ordered by increasing energy. The count--integral covariance is
\begin{equation}
 \operatorname{Cov}(\mathcal E_T,C_i)
 =T\int_{E_{\mathrm{th},i}}^{\infty}E\Phi_{\mathrm d}(E;\bm A)\,\mathrm dE.
 \label{eq:nopileupcrosscov}
\end{equation}
These limits reproduce the same-photon number--energy covariance structure used in earlier count--integral analyses \cite{RoesslCorr2007,Alvarez2014} and provide the low-flux reference for numerical verification.

\subsubsection{Monte Carlo and limiting-case validations}
\label{sec:montecarlovalidation}
\label{sec:studyprotocol}

Monte Carlo validation uses ideal energy response without object attenuation. Each acquisition samples Poisson arrival times at the specified rate, with energy marks drawn from the same spectrum used by the analytical model. Threshold counts are obtained from the superposed pulses, while the integration output sums the energy marks. The count-rate series uses thresholds from 20 to 100 keV in 10-keV increments at 11 incident rates from $10^5$ to $1.2\times10^8$ s$^{-1}$ per pixel. Covariance validation uses the same thresholds at the seven rates listed in table~\ref{tab:mcvalidationbudget}. Acquisition times vary inversely with rate to maintain the expected photon total within each series; the corresponding sample sizes and photon totals are given in the table caption.

\begin{table}[!htb]
\centering
\caption{Monte Carlo acquisition settings for covariance-block validation (figure~\ref{fig:resultsvalidation}(b,c)). Each rate uses $N=10^5$ independent acquisitions with $2\times10^5$ expected incident photons per pixel per acquisition. These settings are separate from the count-rate validation in figure~\ref{fig:resultsvalidation}(a), which uses 1000 acquisitions and $10^5$ expected arrivals per acquisition. Exposure times are rounded; calculations use $T=(2\times10^5)/\lambda_0$ s.}
\label{tab:mcvalidationbudget}
\small
\renewcommand{\arraystretch}{1.12}
\begin{tabular}{@{}lrc@{}}
\hline
\noalign{\vskip 3pt}
$\lambda_0$ (s$^{-1}$) & Exposure $T$ (ms) & \shortstack{Expected total incident photons\\$N\lambda_0 T$} \\[3pt]
\hline
\noalign{\vskip 2pt}
$10^5$ & 2000.000 & $2\times10^{10}$ \\
$3\times10^5$ & 666.667 & $2\times10^{10}$ \\
$10^6$ & 200.000 & $2\times10^{10}$ \\
$3\times10^6$ & 66.667 & $2\times10^{10}$ \\
$10^7$ & 20.000 & $2\times10^{10}$ \\
$3\times10^7$ & 6.667 & $2\times10^{10}$ \\
$9\times10^7$ & 2.222 & $2\times10^{10}$ \\[2pt]
\hline
\end{tabular}
\end{table}

Analytical predictions are compared with sample means and covariances. Approximate 95\% confidence intervals use the normal approximation for sample means and 400 bootstrap resamples of complete acquisition vectors for covariances. Relative covariance errors use the Frobenius norm for the count--count block and the Euclidean norm for the count--integral vector, each normalized by the corresponding analytical norm. Entrywise residuals are $(S_{ij}-\Sigma_{ij})/\sqrt{\Sigma_{ii}\Sigma_{jj}}$, where $\bm S$ and $\bm\Sigma$ are the sample and analytical covariances.

The low-rate limit is evaluated against the compound-Poisson reference in equation~(\ref{eq:weightedpoisson}), using thresholds of 20, 40, 60, 80 and 100 keV together with energy integration at $T=1$ s. Covariance departures are summarized by the RMS of the 36 entries of $(\Sigma-\Sigma_0)_{ij}/\sqrt{\Sigma_{0,ii}\Sigma_{0,jj}}$, where $\bm\Sigma_0$ is the no-pileup covariance. The no-pileup count-rate reference integrates the detected-energy spectrum above each threshold.

For the illustrative variance-to-mean comparison in figure~\ref{fig:covariancerole}, the threshold is 60 keV, with ideal energy response and no object attenuation. Each rate uses 2,000 independent acquisitions with $10^4$ expected incident photons per pixel per acquisition. Monte Carlo variance estimates are shown with pointwise approximate 95\% bootstrap intervals.

\subsubsection{Hybrid detector prototype experiment}
\label{sec:prototypeprotocol}

Physical measurements were acquired using the simultaneous photon-counting and energy-integrating prototype detector described in \cite{WangASIC2022,HPIX2026}, with four $32\times32$ CdTe pixel arrays. The tube voltage was 120 kVp with 2-mm aluminium filtration. Tube current was varied from 1 to 12.5 mA, and the frame duration was 5 ms. The two threshold-count outputs are denoted by $C_1$ and $C_2$, in order of increasing threshold, and the integration output by $\mathcal E_T$. A fixed set of 3519 pixels was retained after excluding array-edge pixels, spatial mean outliers and inactive or invalid pixels, without selecting for covariance agreement. Temporal means and covariances were calculated separately for each pixel and summarized by their medians.

The pre-calibrated 120-keV source spectrum and the Monte Carlo-derived nonideal response provided an approximate energy-mark distribution. The response matrix $R$ was then calibrated by applying Gaussian broadening to match the measured energy resolution of 21.35\% at 93.75 keV. Approximate values of the effective pulse-duration parameter and the two threshold energies were already available; the model used $\tau_g=74.2$ ns and thresholds of 55 and 100 keV. We used the mean-count expression in equation~(\ref{eq:meancount}) to calibrate the proportional relationship between incident photon rate and tube current by minimizing weighted squared differences between logarithmic predicted and measured mean counts. This gave a rate scale of $1.4\times10^6$ s$^{-1}$ per pixel per mA. Integration outputs were converted to model-equivalent energy units using an affine calibration of their means. With the model parameters held fixed, the predicted covariances were then compared with the measured temporal covariances. Thus, the readout means determined the rate and integration calibrations, while the covariances provided a test of the second-order predictions without entering the calibration objective.

\subsubsection{Readout performance comparisons}
\label{sec:thresholdprotocol}
\label{sec:architectureprotocol}
\label{sec:mapprotocol}

The main study compares the CRLBs for each material using the ratio in equation~(\ref{eq:materialcrlbratio}) for water--bone decomposition with and without pileup, using the two energy responses in section~\ref{sec:detectorimplementation}. A $13\times13$ grid spans 0--20 cm water and 0--2 cm bone, at an unattenuated incident rate of $6\times10^7$ s$^{-1}$ per pixel and $T=1$ s. Counting-only readouts use thresholds of 20/55 keV for $K=1$ and 20/55/70 keV for $K=2$; energy integration replaces the highest-threshold count in each hybrid. Each pair is compared at the same object, spectrum, energy response, rate and acquisition time. The $K=1$ case corresponds to the CIX-versus-two-window benchmark \cite{RoesslCIX2011}. The no-pileup reference uses equation~(\ref{eq:weightedpoisson}).

The complementary comparison in section~\ref{sec:discussion} examines material and threshold dependence for water--iodine, water--bone and water--gadolinium. The domains span 0--20 cm water combined with 0--0.03 cm iodine, 0--2 cm bone or 0--0.02 cm gadolinium, at second-material densities of 4.94, 1.85 and 7.901 g cm$^{-3}$, respectively. Both energy responses and $K=1,2$ are evaluated without pileup at $\lambda_0=3\times10^7$ s$^{-1}$ and with pileup at $3\times10^7$ and $9\times10^7$ s$^{-1}$ per pixel, using $T=1$ s. Each domain contains a $5\times5$ grid; taking every other coordinate in each direction gives nine equally weighted threshold-selection points, while the remaining 16 points are reserved for evaluation.

Threshold optimization uses equation~(\ref{eq:thresholdobjective}) independently for each readout, material pair, energy response and pileup condition, with one threshold set used throughout the corresponding domain. All admissible combinations are searched from 20 to 160 keV in 5-keV increments with pileup; candidates without pileup are restricted to values below 120 keV. Thresholds must be separated by at least 10 keV, and each counter must record at least 100 expected counts at every selection point. Performance is summarized by the geometric mean of the CRLB ratios over the 16 held-out points, separately for each material because the determinant objective need not minimize both marginal variances.

\subsubsection{Detection correlations and noise propagation}
\label{sec:noiseprotocol}

The correlation study examines how pileup-dependent readout statistics propagate to material noise at a constant photon budget. It uses 10 cm water plus 0.015 cm iodine, ideal energy response, and the readout pairs $(C_{20},\mathcal E_T)^{\mathsf T}$ and $(C_{20},C_{60})^{\mathsf T}$. Nine incident rates from $10^5$ to $9\times10^7$ s$^{-1}$ per pixel are evaluated with $T=(3\times10^7)/\lambda_0$ s, maintaining $3\times10^7$ expected incident photons per pixel. The independent-event moments in equation~(\ref{eq:weightedpoisson}) provide the no-pileup reference.

At each rate, the analytical covariance and mean sensitivities are used to evaluate $\rho$, $D_\alpha$, $L_\alpha$ and their sum. The condition $G_{\alpha1}G_{\alpha2}<0$ is checked for both materials and readouts before applying equation~(\ref{eq:materialnoisedecomposition}). The propagated variances are compared with the full Gaussian CRLBs, which retain covariance derivatives.

\section{Results}
\label{sec:results}

\subsection{Monte Carlo and limiting-case validations}

\begin{figure}[!htb]
\centering
\includegraphics[width=0.72\linewidth]{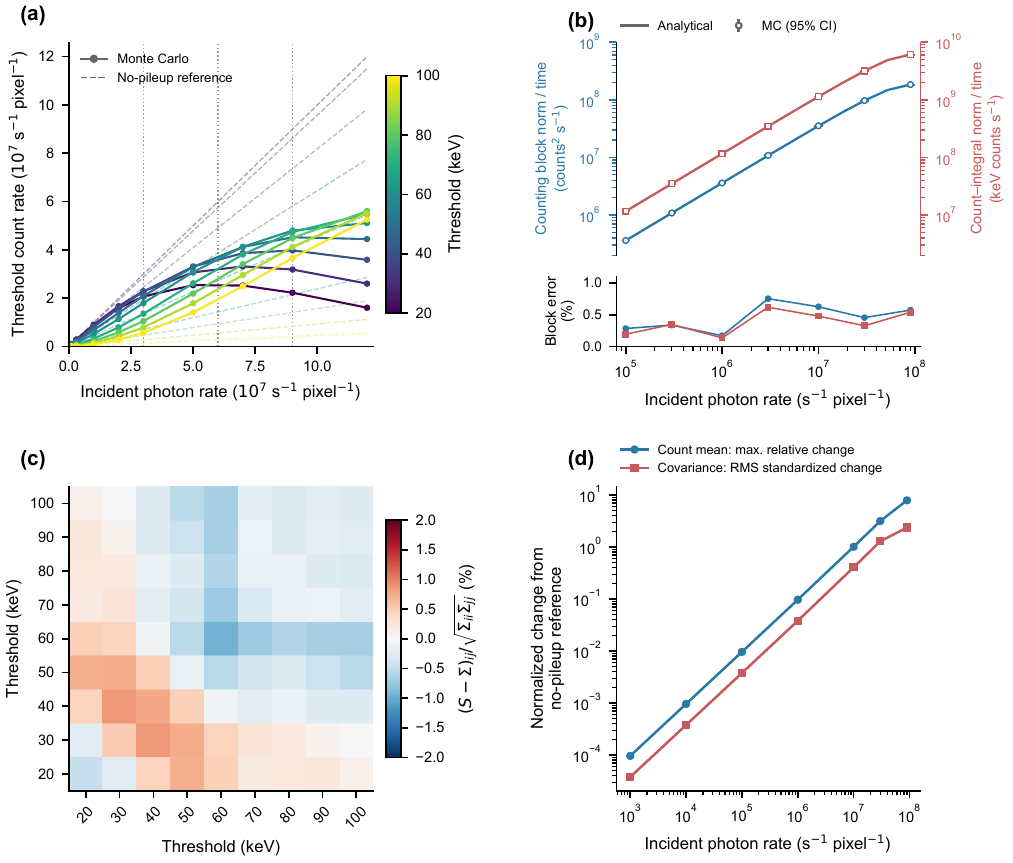}
\caption{Monte Carlo and limiting-case validation of the analytical covariance model. (a) Threshold count rates versus incident photon rate, both per pixel; dashed lines show no-pileup references, and vertical dotted lines mark the three pileup rates used in the spectral imaging performance analysis. (b) Upper: counting-covariance and count--integral covariance norms divided by acquisition time $T$ (blue and red, respectively); bars show pointwise 95\% bootstrap intervals. Lower: relative differences between Monte Carlo estimates and analytical predictions, calculated using the Frobenius norm for the count--count covariance matrix and the Euclidean norm for the count--integral covariance vector, with each norm of the difference divided by the same norm of the analytical prediction. (c) Standardized counting-covariance residuals at $9\times10^7$ s$^{-1}$. (d) Dimensionless departures of the analytical count means and covariances from the no-pileup reference.}
\label{fig:resultsvalidation}
\end{figure}

Figure~\ref{fig:resultsvalidation}(a) shows that pileup suppressed low-threshold counts and increased high-threshold counts relative to the no-pileup reference. At $9\times10^7$ s$^{-1}$, the 20-keV count rate was only 24.8\% of its no-pileup reference, whereas the 100-keV rate reached 8.87 times its reference. These opposite trends reflect the same pulse-overlap process: residual signals prevent new crossings of low thresholds while summed pulses create crossings of high thresholds.

The covariance model remained consistent with Monte Carlo estimates across these changes in counting behavior (figure~\ref{fig:resultsvalidation}(b,c)). Over seven rates from $10^5$ to $9\times10^7$ s$^{-1}$ per pixel, relative errors were 0.17--0.75\% for the count--count covariance block and 0.14--0.62\% for the count--integral covariance vector. Relative errors follow the norm-based definitions in the figure caption. Across all rates, analytical predictions fell within the corresponding Monte Carlo 95\% bootstrap intervals for 300 of 315 distinct count--count covariance entries and all 63 count--integral covariance entries. The normalized entrywise residuals at the highest rate are shown in figure~\ref{fig:resultsvalidation}(c), with $|(S-\Sigma)_{ij}|/\sqrt{\Sigma_{ii}\Sigma_{jj}}$ not exceeding 0.95\%. As an additional check, relative differences in mean counts between the analytical model and Monte Carlo estimates did not exceed 0.0073\% (not shown).

At low rates, the analytical means and covariances approached the no-pileup compound-Poisson reference (figure~\ref{fig:resultsvalidation}(d)). At $10^3$ s$^{-1}$ per pixel, the maximum relative count-mean deviation was $9.60\times10^{-5}$ and the normalized RMS covariance departure was $3.77\times10^{-5}$. This recovery of the independent-event limit complements the Monte Carlo validation at higher rates.

\subsection{Experimental validation with a hybrid detector prototype}
\label{sec:experimentalvalidation}

\begin{figure}[!htb]
\centering
\includegraphics[width=\linewidth]{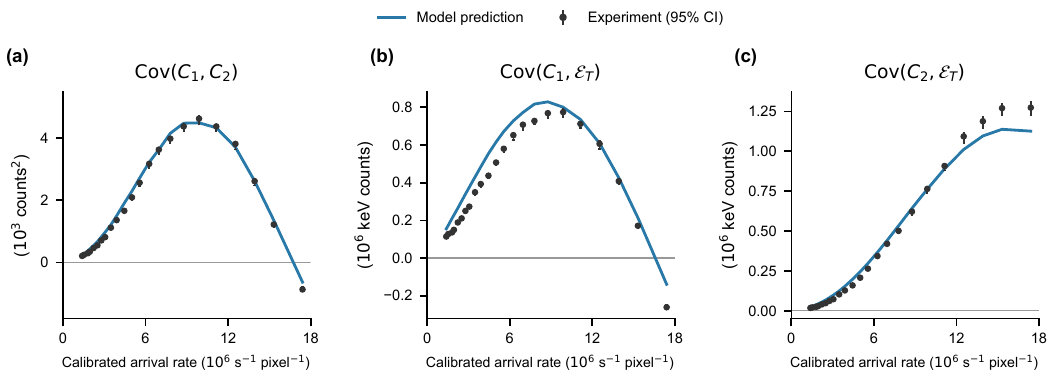}
\caption{Hybrid detector prototype measurements and model predictions. (a) Count--count covariance. (b,c) Covariance of the lower- and higher-threshold counts with energy integration. Black symbols show median within-pixel temporal covariances, with approximate pointwise 95\% block-bootstrap intervals for sampling uncertainty. Blue lines join calculated rates. Integration is expressed in mean-calibrated model-equivalent energy units; experimental settings and calibration are given in section~\ref{sec:prototypeprotocol}.}
\label{fig:prototypevalidation}
\end{figure}

Figure~\ref{fig:prototypevalidation} compares the predicted covariances with measurements from the hybrid detector prototype following the mean-based calibration described in section~\ref{sec:prototypeprotocol}. The model generally reproduced the observed rate-dependent trends. Both the predicted and measured count--count covariance first increased, reached a maximum and then decreased, becoming negative at the highest measured rate (figure~\ref{fig:prototypevalidation}(a)). The covariance between the lower-threshold count and energy integration showed a similar rise, turnover and sign change (figure~\ref{fig:prototypevalidation}(b)), although differences in magnitude remained.

The covariance between the higher-threshold count and energy integration remained positive in both the measurements and model predictions (figure~\ref{fig:prototypevalidation}(c)). Both increased over the low-to-intermediate rate range, but their discrepancy grew at high rates: the measurements continued to rise before levelling off, whereas the model prediction flattened and then decreased slightly, underestimating the measured covariance. Overall, the measurements broadly followed the predicted covariance trends; the origin of the differences at high rates remains to be established.

\FloatBarrier
\subsection{Pileup-induced changes of relative advantages in readout modes across~basis-material~map}
\label{sec:resultsmaps}

\begin{figure}[!htb]
\centering
\includegraphics[width=0.75\linewidth]{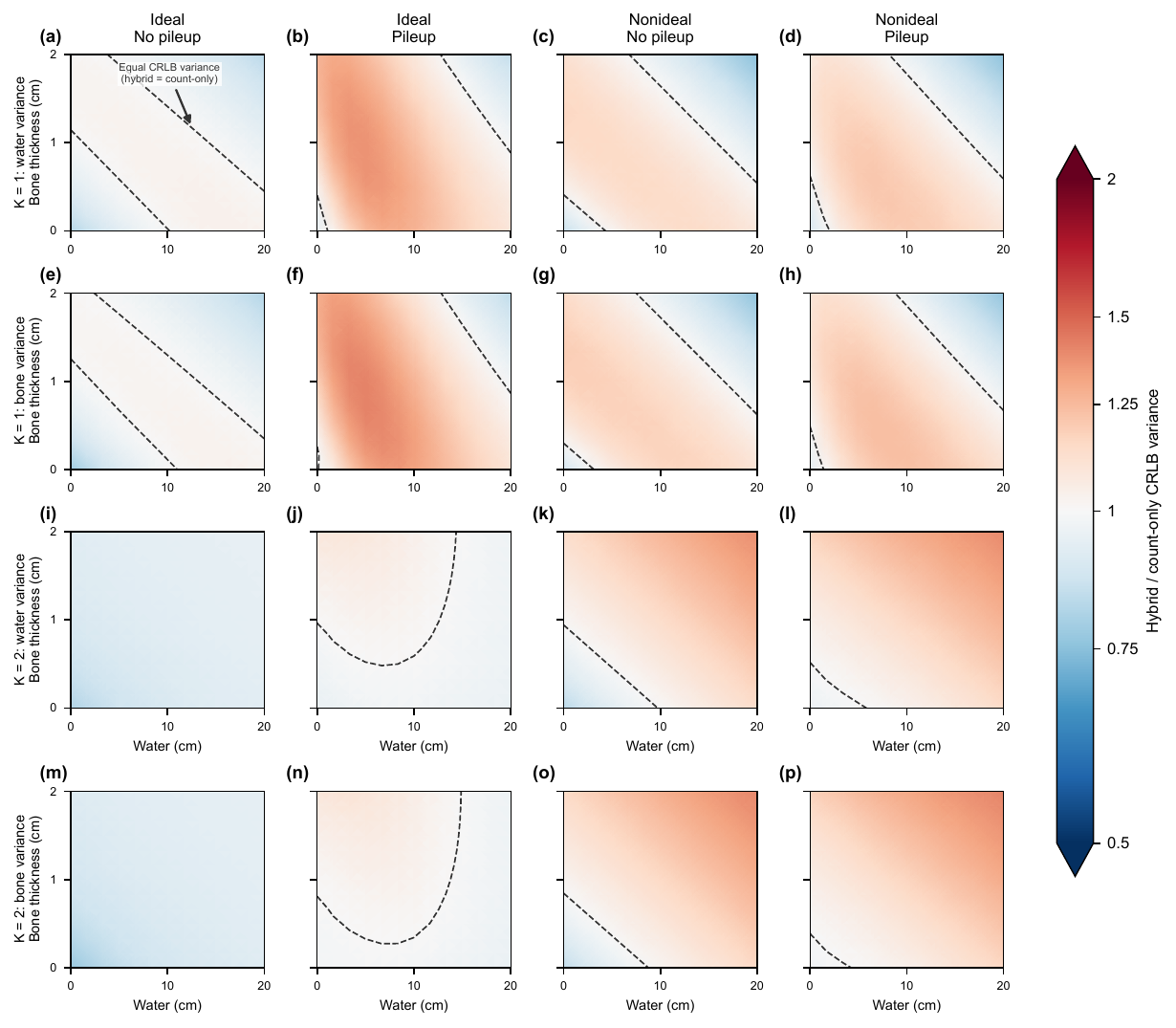}
\caption{Basis-material variance ratios for water--bone decomposition at an incident rate of $6\times10^7$ s$^{-1}$ per pixel and $T=1$ s. The colour bar reports the integrating--counting hybrid/counting-only variance ratio on a logarithmic scale centred at one; blue indicates a smaller hybrid variance and red a smaller counting-only variance. Rows (from top to bottom) show water and bone for $K=1$, followed by water and bone for $K=2$; the row labels identify the estimated basis material, and the vertical axis is bone thickness. Columns show ideal no-pileup, ideal pileup, nonideal no-pileup and nonideal pileup. For $K=1$, the hybrid is $C_{20}+\mathcal E_T$ and counting only is $C_{20},C_{55}$; for $K=2$, the hybrid is $C_{20},C_{55}+\mathcal E_T$ and counting only is $C_{20},C_{55},C_{70}$. Each map contains the $13\times13$ water--bone thickness grid. Dashed contours mark equal CRLB variance (hybrid = counting only), as labelled in panel (a); colour is interpolated between grid points.}
\label{fig:resultsmaps}
\end{figure}

The analytical covariance model predicts a reduced relative benefit of energy integration over much of the water--bone domain when pileup is included (figure~\ref{fig:resultsmaps}). The maps compare the hybrid and counting-only readouts defined in section~\ref{sec:mapprotocol}; a higher variance ratio means that the additional counting channel is relatively more favourable.

For $K=1$ (the top two rows), the variance ratios span values below and above one even without pileup. Under ideal energy response, pileup increases the ratios throughout the thickness domain, raising the maxima from 1.033 to 1.369 for water and from 1.028 to 1.412 for bone. The regions with ratios above one expand substantially. With nonideal energy response, the changes are smaller and include local decreases; the maxima rise from 1.152 to 1.205 for water and from 1.184 to 1.235 for bone, while regions with ratios below one remain.

For $K=2$ (the bottom two rows), pileup increases the variance ratios throughout the thickness domain under both energy responses. Under ideal energy response, the ratios are below one everywhere without pileup. Their ranges shift from 0.810--0.945 to 0.958--1.082 for water and from 0.768--0.939 to 0.956--1.091 for bone, crossing one over part of the domain. With nonideal energy response, the ratios already exceed one over most of the domain without pileup. Pileup further contracts the regions with ratios below one, while the maxima change only slightly, from 1.377 to 1.386 for water and from 1.399 to 1.408 for bone.

\subsection{Noise correlations under pileup and their contribution to basis-material noise}
\label{sec:resultscorrelations}

\begin{figure}[!htb]
\centering
\includegraphics[width=\linewidth]{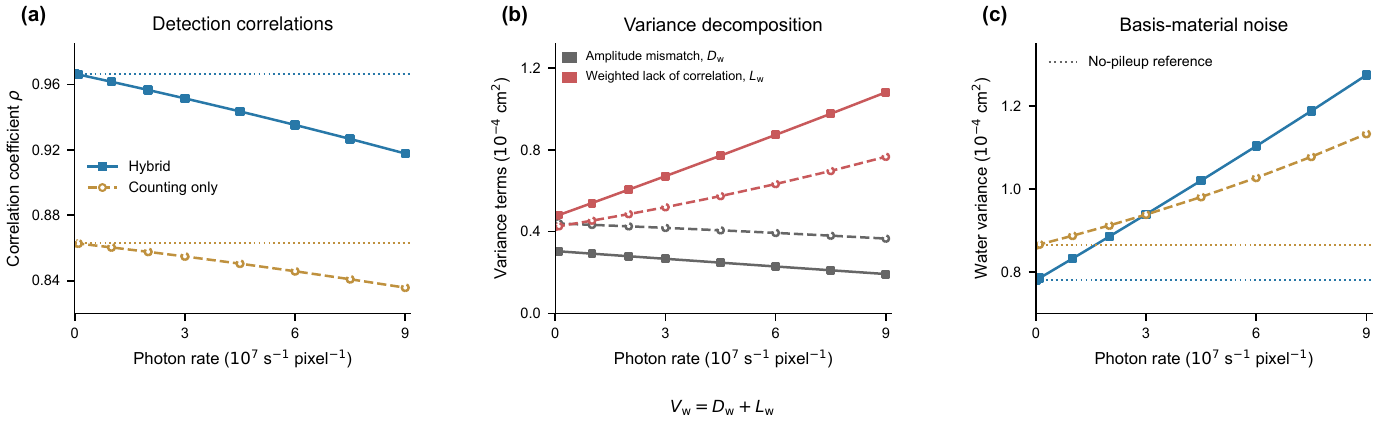}
\caption{From detection correlations to basis-material noise under pileup for the water--iodine comparison with ideal energy response. (a) Correlation coefficients for $(C_{20},\mathcal E_T)$ and $(C_{20},C_{60})$. (b) Water-variance components from equation~(\ref{eq:materialnoisedecomposition}): amplitude mismatch $D_{\rm w}$ (grey) and weighted lack of correlation $L_{\rm w}$ (red). (c) Their sum, the propagated water variance. Solid lines with filled squares denote the hybrid; dashed lines with open circles denote counting only. Blue and ochre distinguish the readouts in (a,c), and dotted lines in those panels denote no-pileup references. Rates are incident photon rates per pixel; the expected incident photon total is fixed at $3\times10^7$. Lines join computed rates.}
\label{fig:resultsmechanism}
\end{figure}

The water--iodine analysis uses the model to examine the contribution of detection correlations to the performance changes seen above (figure~\ref{fig:resultsmechanism}). The photon total is held constant as the rate increases, so the comparison follows changes in readout statistics and their propagation to material noise under PPEs (section~\ref{sec:noiseprotocol}).

Both readout pairs were positively correlated without pileup, but the hybrid correlation decreased more strongly as pileup increased (figure~\ref{fig:resultsmechanism}(a)). From the no-pileup reference to $9\times10^7$ s$^{-1}$ per pixel, the correlation coefficient fell by 5.05\% for the hybrid and 3.15\% for counting only, relative to their respective no-pileup values. The hybrid nevertheless retained the higher correlation throughout the sweep. Figure~\ref{fig:resultsmechanism}(b) resolves the water variance into two additive components. The amplitude-mismatch term $D_{\rm w}$ decreased in both readouts, by $1.12\times10^{-5}$ cm$^2$ for the hybrid and $0.742\times10^{-5}$ cm$^2$ for counting only. The weighted lack-of-correlation term $L_{\rm w}$ increased by much larger amounts: $6.07\times10^{-5}$ and $3.43\times10^{-5}$ cm$^2$, respectively. The reductions in $D_{\rm w}$ were of similar magnitude, whereas the increase in $L_{\rm w}$ was substantially larger for the hybrid. Since the two components add to the water variance, this larger rise in $L_{\rm w}$ more than offset the hybrid's greater reduction in $D_{\rm w}$. Their sum increased by $4.94\times10^{-5}$ cm$^2$ (63\%) for the hybrid, compared with $2.68\times10^{-5}$ cm$^2$ (31\%) for counting only, explaining the reversal in figure~\ref{fig:resultsmechanism}(c): the hybrid started with lower water variance, but the curves crossed near $3\times10^7$ s$^{-1}$. Above this rate, counting only had the lower water variance.

The hybrid thus showed both a greater relative decrease in positive detection correlation and a larger increase in water variance. Across all displayed conditions and both materials, the propagated variances agreed with the full Gaussian CRLBs to within $8\times10^{-7}$ in relative terms. These small differences support using the linear propagation decomposition to analyse basis-material noise under the conditions studied here. This is consistent with the finding of Alvarez \cite{Alvarez2014} that neglecting covariance derivatives has little effect on Gaussian CRLBs at sufficiently large photon counts, including in the presence of pileup.

\section{Discussion}
\label{sec:discussion}

The water--bone maps in section~\ref{sec:resultsmaps} used a particular material pair and prescribed thresholds. To assess whether their trend persisted beyond this choice, we compared three material pairs, both energy responses and two readout dimensions using fixed and independently optimized thresholds (figure~\ref{fig:resultsoverview}). The readout configurations and selected thresholds are listed in appendix~\ref{app:thresholdconfigurations}. Pileup generally raised the hybrid/counting-only CRLB ratio, shifting relative performance towards the additional counting channel without necessarily reversing the advantage. The hybrid still gave lower bounds for both materials in 9 of 12 water--gadolinium configurations with each threshold strategy. Thus, the trend was also observed beyond the original example, but its magnitude and whether the advantage reversed depended on the material pair, energy response and thresholds. Recent PCCT optimization studies have also shown that optimal energy settings depend on the material-separation task and object size \cite{Bhattarai2026}, further motivating comparisons across material pairs and threshold settings. The covariance model enabled this broader assessment using the readout variances and correlations at each pileup condition.

\begin{figure}[!htb]
\centering
\includegraphics[width=0.75\linewidth]{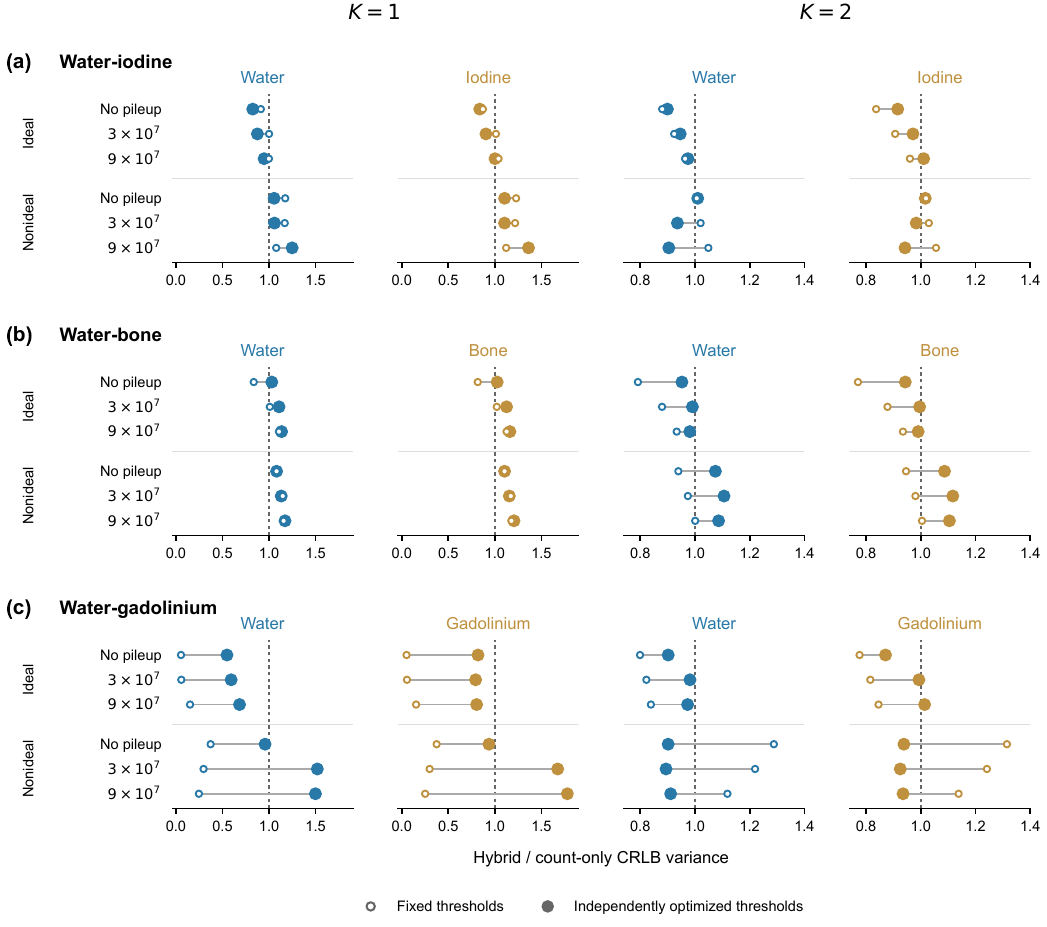}
\caption{CRLB variance ratios for (a) water--iodine, (b) water--bone and (c) water--gadolinium. Columns group $K=1$ and $K=2$, with water in blue and the second material in ochre. Rows identify the energy response and pileup condition; rates are unattenuated per-pixel rates in s$^{-1}$, and the no-pileup reference uses $3\times10^7$ s$^{-1}$. Open and filled circles denote fixed and independently optimized thresholds. Fixed readouts are $[20]+\mathcal E_T$ versus $[20,60]$ for $K=1$, and $[20,60]+\mathcal E_T$ versus $[20,60,100]$ for $K=2$ (thresholds in keV). The independently optimized thresholds are listed in table~\ref{tab:figure4thresholds} in appendix~\ref{app:thresholdconfigurations}. Each marker is the geometric mean over 16 held-out material points; joining lines pair threshold strategies, and a white-centred disc indicates coincident markers. Values below the dashed line favour the hybrid.}
\label{fig:resultsoverview}
\end{figure}

\begin{figure}[!htb]
\centering
\includegraphics[width=0.70\linewidth]{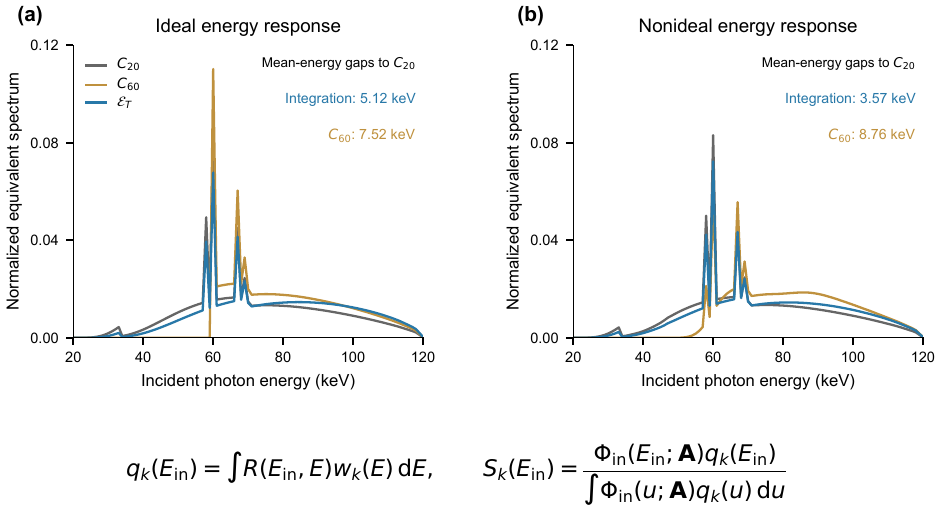}
\caption{Normalized equivalent spectra without pileup for (a) ideal and (b) nonideal energy responses, using the water--iodine object and readouts of figure~\ref{fig:resultsmechanism}. Curves show $C_{20}$, $C_{60}$ and energy integration; the annotated mean-energy gaps are relative to $C_{20}$. The equations below the panels define the channel weighting and normalized equivalent spectra; symbols are explained in the text.}
\label{fig:resultsspectralresponse}
\end{figure}

\phantomsection
\label{sec:spectralseparation}
\label{sec:resultsenergyspectra}
Spectral separation was also examined to explore the reduced integration benefit with nonideal energy response. Using the water--iodine object and readouts of section~\ref{sec:resultscorrelations} without pileup, the normalized equivalent spectrum $S_k$ of each channel is defined in figure~\ref{fig:resultsspectralresponse}. Here, $\Phi_{\rm in}$ is the attenuated incident spectrum, $q_k$ is the expected channel contribution per photon, and $w_k(E)=\mathbf1\{E\geq E_{\rm th,k}\}$ for counting or $w_k(E)=E$ for integration. Separation is summarized by the difference in mean energies $\int E_{\rm in}S_k(E_{\rm in})\,\mathrm dE_{\rm in}$. With nonideal energy response, this gap decreased from 5.12 to 3.57 keV for the hybrid but increased from 7.52 to 8.76 keV for counting only (figure~\ref{fig:resultsspectralresponse}(a,b)). These results provided an exploratory comparison of spectral separation between the two readouts.

The discrepancies in the prototype comparison (section~\ref{sec:experimentalvalidation}) may reflect several experimental and modelling uncertainties. In the prototype measurements, relatively high counting thresholds were chosen to reduce the influence of electronic noise, while some uncertainty remains in their calibrated energies. The relationship between tube current and incident photon rate was also calibrated from mean counts because the rate at each pixel could not be measured precisely under the available experimental conditions. With acquisition durations kept the same at all tube currents, the low-current measurements had larger relative counting noise, and the x-ray source output was also less stable at these low tube currents. These measurements therefore received slightly lower weights in the calibration. In addition, the prototype detector exhibits an approximately exponential pulse decay, but the pulse shape used in the model does not exactly match the actual waveform. The measurements may also be affected by other nonideal effects not accounted for in the model. The experimental comparison consequently provided stronger evidence for overall covariance trends than for precise quantitative agreement. Nevertheless, the predicted second-order statistics broadly reproduced the measured trends after calibration using only readout means, with no covariance data entering the fitting objective. This agreement supported the practical relevance of the covariance model.

The applicability of the present model depends on the pulse shape and counting behavior of the detector. It assumes stationary Poisson arrivals and linear superposition of causal monopolar pulses with an instantaneous rise and no threshold upcrossings between arrivals. Extending the model to finite rise times or secondary upcrossings would require a more general crossing description. The current counting rule represents paralyzable-like behavior; applying the model to detectors with nonparalyzable or mixed pileup behavior would require extra adaptation. Future work should extend the pulse and counting models to a broader range of detector designs and validate them against experimental data. Incorporating the predicted covariance into statistical iterative reconstruction and material decomposition is another direction.

\section{Conclusion}

We proposed a unified analytical covariance model for count--count and count--integral covariances in counting-only and integrating--counting hybrid detectors with paralyzable-like counting behavior, retaining pulse shape and residual signals. The model was proved to be consistent with the classical paralyzable dead-time statistics under simplifying assumptions and was validated against Monte Carlo simulations and no-pileup limits. It further reproduced the overall covariance trends measured with a hybrid detector prototype over the tested incident count-rate range, providing further evidence of its practical relevance. The model revealed that pileup generally increased the ratio of the hybrid's basis-material variance to the counting-only variance, making an additional high-energy counting channel relatively more favourable than energy integration, while weakened count--integral correlation contributed to the hybrid's larger increase in basis-material noise. These applications and preliminary findings demonstrated the capability of our proposed model for spectral imaging analysis and optimization under PPEs.

\pdfbookmark[1]{Acknowledgments}{acknowledgments}
\ack{\begingroup\leavevmode\justifying\sloppy
This project was supported in part by Beijing Natural Science Foundation (No. L252021), and the National Key R\&D Program of China (No. 2024YFC2417500).
\par\endgroup}

\appendix

\numberwithin{equation}{section}

\section{Covariance derivation using Palm conditioning}
\label{app:palm}

\subsection{Two-fold Palm construction and reduced-background states}

Represent the stationary marked Poisson point process of photon arrivals and energy marks by the Poisson random measure
\begin{equation}
 \mathcal N=\sum_n\delta_{(t_n,E_n)},
 \qquad
 \nu(\mathrm dt,\mathrm dE)=\lambda\,\mathrm dt\,\mathcal P_E(\mathrm dE),
 \label{app:poissonmeasure}
\end{equation}
on $\mathbb R\times\mathbb R_+$. We assume $\lambda<\infty$, $\mathbb E[E^2]<\infty$, and a bounded, nonnegative, measurable causal kernel $g\in L^1(\mathbb R_+)\cap L^2(\mathbb R_+)$. These sufficient conditions ensure that the shot-noise states and the second moments used below exist. They do not require the state distributions to have ordinary densities. Palm expectations are denoted by $\mathbb E^{0,\tau}$. Standard definitions of Palm distributions, the multivariate Campbell--Mecke equation and Slivnyak's theorem are given by Daley and Vere-Jones and by Last and Penrose \cite{DaleyVereJones2008,LastPenrose2017}.

Under the two-fold Palm law associated with arrivals at $0$ and $\tau>0$, Slivnyak's theorem gives the distributional representation
\begin{equation}
 \mathcal N^{0,\tau}\ \overset{\mathrm d}{=}
 \mathcal N^\star+\delta_{(0,E_0)}+\delta_{(\tau,E_\tau)},
 \label{app:slivnyak}
\end{equation}
where $\mathcal N^\star$ is an independent copy of $\mathcal N$, and $E_0$ and $E_\tau$ are independent marks with distribution $\mathcal P_E$, independent of $\mathcal N^\star$. Equivalently, the reduced Palm process obtained after deleting the two selected arrivals has the original Poisson law. We refer to $\mathcal N^\star$ as the reduced Poisson background. This property permits the selected pulses to be separated from the reduced background without double counting.

Let the causal kernel satisfy $g(s)=0$ for $s<0$. The reduced-background shot-noise states evaluated immediately before the two selected arrivals are
\begin{align}
 X_0^\star={}&
 \int_{(-\infty,0)\times\mathbb R_+}
 E g(-t)\,\mathcal N^\star(\mathrm dt,\mathrm dE),\notag\\
 X_\tau^\star={}&
 \int_{(-\infty,0)\times\mathbb R_+}
 E g(\tau-t)\,\mathcal N^\star(\mathrm dt,\mathrm dE)\notag\\
 &+\int_{(0,\tau)\times\mathbb R_+}
 E g(\tau-t)\,\mathcal N^\star(\mathrm dt,\mathrm dE).
 \label{app:backgroundstates}
\end{align}
These reduced-background states exclude both selected arrivals. The actual pre-arrival states under the two-fold Palm law are therefore
\begin{equation}
 X^{0,\tau}(0^-)=X_0^\star,
 \qquad
 X^{0,\tau}(\tau^-)=X_\tau^\star+E_0g(\tau).
 \label{app:actualstates}
\end{equation}
The explicit residual $E_0g(\tau)$ occurs once: it is absent from $X_\tau^\star$ because the selected arrival at 0 has been removed from the reduced Poisson background.

Under the one-fold Palm law, the same construction gives a pre-arrival state $X^0(0^-)$ generated only by its reduced Poisson background. Slivnyak's theorem and causality therefore imply
\begin{equation}
 X^0(0^-)\ \overset{\mathrm d}{=}\
 X^{0,\tau}(0^-)\ \overset{\mathrm d}{=}\ X_0^\star,
 \label{app:firststateequivalence}
\end{equation}
and all three variables have distribution $\mathcal P_X$. The first two variables are defined under different Palm laws, so equation~(\ref{app:firststateequivalence}) states equality in distribution. They can be realized as the same $X_0^\star$ when the constructions are coupled through a common reduced background. The distinction becomes essential only at the later selected arrival, where $E_0g(\tau)$ is part of the actual pre-arrival state.

For a Poisson random measure, the characteristic functional is
\begin{equation}
 \mathbb E\!\left[
 \exp\!\left(i\int h(t,E)\,\mathcal N^\star(\mathrm dt,\mathrm dE)\right)
 \right]
 =\exp\!\left\{
 \int\left[\exp(ih(t,E))-1\right]\nu(\mathrm dt,\mathrm dE)
 \right\}.
 \label{app:poissonfunctional}
\end{equation}
Applying equation~(\ref{app:poissonfunctional}) separately to arrivals before 0 and those between 0 and $\tau$, and writing $\varphi_E(\omega)=\mathbb E[\exp(i\omega E)]$, gives
\begin{align}
 \mathbb E\!\left[e^{i\omega_1X_0^\star+i\omega_2X_\tau^\star}\right]
 =\exp\Bigg\{&\lambda\int_0^\infty
 \left[\varphi_E\!\left(\omega_1g(s)+\omega_2g(s+\tau)\right)-1\right]\mathrm ds\notag\\
 &+\lambda\int_0^\tau
 \left[\varphi_E\!\left(\omega_2g(s)\right)-1\right]\mathrm ds\Bigg\}.
 \label{app:jointcf}
\end{align}
This is equation~(\ref{eq:twopointcf}) and it specifies the two-time distribution $\mathcal P_\tau$ of the reduced-background shot-noise states. If that distribution is absolutely continuous, its density is denoted by $f_\tau$. The same Poisson characteristic-functional argument underlies the one-time level-crossing formulation \cite{Roessl2016,Bierme2012}.

\subsection{Threshold-count covariance}
\label{app:countcovariance}

The derivation starts from the covariance identity
\begin{equation}
 \operatorname{Cov}(C_i,C_j)
 =\mathbb E[C_iC_j]-\mathbb E[C_i]\mathbb E[C_j].
 \label{app:covarianceidentity}
\end{equation}
The means are $\mathbb E[C_i]=\lambda Tp_i$ and $\mathbb E[C_j]=\lambda Tp_j$, as given by equation~(\ref{eq:meancount}), so the remaining task is to evaluate the second moment $\mathbb E[C_iC_j]$. The upcrossing probabilities $p_i$ and $p_{ij}$ for a single arrival and the joint upcrossing probability $P_{ij}(\tau)$ for two distinct arrivals are defined in the main text. The reduced-background states and the earlier selected photon's residual in equations~(\ref{app:slivnyak}) and~(\ref{app:actualstates}) provide their Palm representation.

The count product separates into same-arrival and distinct-arrival contributions:
\begin{equation}
 C_iC_j
 =\sum_{t_n\in[0,T]}I_i(t_n)I_j(t_n)
 +\sum_{\substack{t_n,t_m\in[0,T]\\ n\ne m}}
 I_i(t_n)I_j(t_m).
 \label{app:countproductdecomposition}
\end{equation}
The first-order Campbell--Mecke equation gives the expectation of the first sum as $\lambda T p_{ij}$. The second-order equation and stationarity give
\begin{align}
 \mathbb E[C_iC_j]
 ={}&\lambda Tp_{ij}
 +\lambda^2\int_0^T\!\int_0^T
 \mathbb E^{t,s}[I_i(t)I_j(s)]\,\mathrm dt\,\mathrm ds\notag\\
 ={}&\lambda Tp_{ij}
 +\lambda^2\int_{-T}^{T}(T-|\tau|)P_{ij}(\tau)\,\mathrm d\tau .
 \label{app:countsecondmoment}
\end{align}
For signed lags, stationarity gives $P_{ij}(-\tau)=P_{ji}(\tau)$. Since $\overline C_i\,\overline C_j=\lambda^2T^2p_ip_j$ and $T^2=\int_{-T}^{T}(T-|\tau|)\,\mathrm d\tau$, subtracting the product of means yields equation~(\ref{eq:countcov}). The first term is the same-arrival contribution; the remaining term is the centered contribution from distinct, temporally ordered arrivals.

\subsection{Count--integral covariance}
\label{app:countintegral}

The main text gives the computable definitions, the causal evaluation of the ordered statistic, and the final covariance in equations~(\ref{eq:mixedmoments})--(\ref{eq:countintegralcov}). This appendix supplies only the Campbell--Mecke derivation; it introduces no additional moments or alternative covariance formula. Within the calibrated linear range, write the integration output as $\mathcal E_T=\sum_{t_m\in[0,T]}E_m$. Its product with the threshold count separates into same-arrival and distinct-arrival contributions:
\begin{equation}
 C_i\mathcal E_T
 =\sum_{t_n\in[0,T]}I_i(t_n)E_n
 +\sum_{\substack{t_n,t_m\in[0,T]\\ n\ne m}}I_i(t_n)E_m.
 \label{app:mixedproductdecomposition}
\end{equation}
The first-order Campbell--Mecke equation turns the same-arrival sum into $\lambda Tm_{i,\mathrm{EI}}$. Applying the second-order equation to the distinct-arrival sum gives
\begin{align}
 \mathbb E[C_i\mathcal E_T]
 ={}&\lambda Tm_{i,\mathrm{EI}}
 +\lambda^2\int_0^T\!\int_0^T
 \mathbb E^{t,s}[I_i(t)E_s]\,\mathrm dt\,\mathrm ds\notag\\
 ={}&\lambda Tm_{i,\mathrm{EI}}
 +\lambda^2\int_0^T(T-\tau)
 \left[M_{i,\mathrm{EI}}(\tau)+M_{\mathrm{EI},i}(\tau)\right]\,\mathrm d\tau .
 \label{app:mixedsecondmoment}
\end{align}
The two triangular regions $t<s$ and $s<t$ give $M_{i,\mathrm{EI}}(\tau)$ and $M_{\mathrm{EI},i}(\tau)$, respectively, with $\tau=|s-t|>0$; stationarity gives the weight $T-\tau$ for each order. The diagonal has zero measure and the same-arrival contribution is already included separately. Since $\overline C_i\,\mathbb E[\mathcal E_T]=\lambda^2T^2p_i m_{\mathrm{EI}}$ and $T^2=2\int_0^T(T-\tau)\,\mathrm d\tau$, subtracting the product of means from equation~(\ref{app:mixedsecondmoment}) gives the first equality in equation~(\ref{eq:countintegralcov}). Equation~(\ref{eq:futurefactorization}) makes the centered $M_{i,\mathrm{EI}}$ contribution vanish, leaving the $M_{\mathrm{EI},i}$ contribution evaluated by equation~(\ref{eq:pastmixedmoment}) and hence the second equality. In the no-pileup limit this distinct-arrival term vanishes, and the same-arrival term reduces to equation~(\ref{eq:nopileupcrosscov}).

\subsection{Discrete and singular components of the background-state distributions}
\label{app:distributioncomponents}

For an exponential pulse $g(s)=e^{-s/\tau_g}$, $s>0$, let $B_\tau$ be the event that the reduced Poisson background has no arrival in $(0,\tau)$. Then $\Pr(B_\tau)=e^{-\lambda\tau}$, and on this event
\begin{equation}
 X_\tau^\star=e^{-\tau/\tau_g}X_0^\star.
 \label{app:singularline}
\end{equation}
The event $B_\tau$ is independent of the background before 0. Hence, for any bounded measurable function $H$ and $\lambda>0$,
\begin{align}
 \int H(x_0,x_\tau)\,\mathcal P_\tau(\mathrm dx_0,\mathrm dx_\tau)
 ={}&e^{-\lambda\tau}\int H(x,e^{-\tau/\tau_g}x)\,\mathcal P_X(\mathrm dx)
 \notag\\
 &+(1-e^{-\lambda\tau})
 \mathbb E[H(X_0^\star,X_\tau^\star)\mid B_\tau^c].
 \label{app:singulardecomposition}
\end{align}
The first term places probability mass on a line in the two-dimensional state space. Thus, $\mathcal P_\tau$ need not possess an ordinary two-dimensional density, even when $\mathcal P_X$ has a density. No absolute-continuity assumption is made for the conditional distribution in the second term.

For a pulse that is positive on $(0,W)$ and zero thereafter, with strictly positive marks, $\mathcal P_X$ has an atom at zero of mass $e^{-\lambda W}$. With the deterministic marks and rectangular pulse in appendix~\ref{app:deadtime}, the whole distribution is discrete. The measure integrals in equations~(\ref{eq:meancount}), (\ref{eq:orderedcorrelation}) and (\ref{eq:sameevent}) include these contributions. Numerical Fourier evaluation must account for their probability mass when integrating the discontinuous threshold indicators; convergence of a smooth density approximation alone is insufficient.

\Needspace{5\baselineskip}
\section{Analytical consistency with the classical paralyzable dead-time model}
\label{app:deadtime}

Under a well-defined special case, the general level-crossing formulation reproduces the classical paralyzable dead-time statistics exactly, providing an analytical consistency check of both its one-time and residual-pulse-dependent two-time components. Consider a stationary Poisson arrival process of rate $\lambda$ with deterministic detected-energy marks and a rectangular pulse,
\begin{equation}
 \mathcal P_E=\delta_{E_0},
 \qquad
 g(s)=
 \begin{cases}
  1, & 0<s<W,\\
  0, & s\geq W,
 \end{cases}
 \qquad
 0<E_{\mathrm{th}}<E_0,
 \label{app:deadtimeassumptions}
\end{equation}
where $\delta_{E_0}$ is the unit point mass at $E_0$, and $g(s)=0$ for $s<0$. Values assigned at the pulse discontinuities do not affect the counting statistics. Immediately before an arrival at $t_n$, the shot-noise state is
\begin{equation}
 X(t_n^-)=E_0N\!\left((t_n-W,t_n)\right),
 \label{app:rectangularstate}
\end{equation}
where $N(A)$ is the number of background arrivals in the interval $A$. Because the threshold lies below one photon amplitude, equation~(\ref{eq:indicator}) becomes
\begin{equation}
 I(t_n)=\mathbf 1\!\left\{N\!\left((t_n-W,t_n)\right)=0\right\}.
 \label{app:paralyzableindicator}
\end{equation}
Thus an arrival is recorded precisely when it is preceded by an arrival-free interval of length $W$. Every arrival contributes a pulse of duration $W$, including an arrival that is not recorded, so equation~(\ref{app:paralyzableindicator}) is the type II paralyzable dead-time rule with dead time $W$.

Substitution of equation~(\ref{app:deadtimeassumptions}) into the one-time characteristic function gives
\begin{equation}
 \Psi_X(\omega)=
 \exp\!\left\{\lambda W\left(e^{i\omega E_0}-1\right)\right\},
 \label{app:rectangularcf}
\end{equation}
so $X/E_0$ is Poisson distributed with mean $\lambda W$. The recording probability for a single arrival and the mean count are therefore
\begin{equation}
 p_{\mathrm{rec}}=\mathbb P^0\!\left(X(0^-)<E_{\mathrm{th}}\right)
 =e^{-\lambda W},
 \qquad
 \overline C=\lambda T e^{-\lambda W}.
 \label{app:deadtimemean}
\end{equation}

For selected arrivals at 0 and $\tau>0$, the ordered product moment $S(\tau)=\mathbb E^{0,\tau}[I(0)I(\tau)]$ is
\begin{equation}
 S(\tau)=
 \begin{cases}
  0, & 0<\tau<W,\\
  e^{-2\lambda W}, & \tau\geq W.
 \end{cases}
 \label{app:deadtimepair}
\end{equation}
For $0<\tau<W$, the residual $E_0g(\tau)=E_0$ from the selected arrival at 0 keeps the waveform above threshold and precludes an upcrossing at $\tau$. For $\tau\geq W$, that residual has vanished and the two recording decisions depend on disjoint length-$W$ Poisson intervals; hence they are independent and $S(\tau)=p_{\mathrm{rec}}^2$. This hard exclusion at short lag is the part of the reduction that directly tests the explicit selected-arrival residual in equation~(\ref{eq:orderedcorrelation}).

For a single threshold, the same-arrival moment is $\mathbb E^0[I^2]=p_{\mathrm{rec}}$. Inserting equation~(\ref{app:deadtimepair}) into equation~(\ref{eq:countcov}) gives the exact finite-window variance
\begin{equation}
 \operatorname{Var}(C)=
 \begin{cases}
  \lambda Tp_{\mathrm{rec}}-\lambda^2T^2p_{\mathrm{rec}}^2,
   & 0<T\leq W,\\[2mm]
  \lambda Tp_{\mathrm{rec}}-2\lambda^2TWp_{\mathrm{rec}}^2
  +\lambda^2W^2p_{\mathrm{rec}}^2,
   & T\geq W.
 \end{cases}
 \label{app:deadtimevariancepiecewise}
\end{equation}
The short-window branch is Bernoulli because at most one count can be recorded. For the usual acquisition regime $T\geq W$, using $p_{\mathrm{rec}}=e^{-\lambda W}$ yields
\begin{equation}
 \operatorname{Var}(C)
 =\lambda T e^{-\lambda W}
 \left[1-\left(2\lambda W-\frac{\lambda W^2}{T}\right)
 e^{-\lambda W}\right].
 \label{app:yufesslervariance}
\end{equation}
Under the identification $C=Y(T)$ and $W=\tau_{\mathrm d}$, equations~(\ref{app:deadtimemean}) and (\ref{app:yufesslervariance}) coincide with equations~(25) and (27), respectively, of Yu and Fessler for their type II paralyzable model \cite{Yu2000}. In particular,
\begin{equation}
 \lim_{T\to\infty}\frac{\operatorname{Var}(C)}{\overline C}
 =1-2\lambda W e^{-\lambda W},
 \label{app:deadtimefano}
\end{equation}
which is their equation~(28). This reduction simultaneously checks the mean rate, the short-lag exclusion generated by the residual pulse, and the finite-window covariance integral. The equivalence is confined to the monoenergetic, rectangular-pulse, low-threshold conditions in equation~(\ref{app:deadtimeassumptions}); general energy marks, energy response, pulse shapes and thresholds retain the waveform- and threshold-dependent level-crossing statistics used in the main analysis.

\numberwithin{table}{section}
\par\medskip\noindent
\begin{minipage}{\linewidth}
\section{Optimized threshold configurations}
\label{app:thresholdconfigurations}

Table~\ref{tab:figure4thresholds} records the independently selected thresholds used in figure~\ref{fig:resultsoverview}. Selection uses equation~(\ref{eq:thresholdobjective}) on the 5-keV candidate lattice and nine material points. Each configuration is then held fixed over the material grid, including the 16 held-out points, and is shared by the variance endpoints for the water and second basis-material estimates. The integrating--counting hybrid comprises $K$ counters and an energy-integrating channel; the counting-only architecture comprises $K+1$ counters.

\par\medskip
\begingroup
\captionsetup{type=table}
\centering
\caption{Independently selected counting thresholds (keV) for figure~\ref{fig:resultsoverview}. Numerical pileup conditions give the incident photon rates per pixel in s$^{-1}$; ``No pileup'' denotes the independent-event reference.}
\label{tab:figure4thresholds}
\small
\setlength{\tabcolsep}{6pt}
\renewcommand{\arraystretch}{1.10}
\begin{tabular}{@{}llcccc@{}}
\hline
 & & \multicolumn{2}{c}{$K=1$} & \multicolumn{2}{c}{$K=2$} \\
\cline{3-4}\cline{5-6}
\shortstack{Energy\\response} & Pileup condition & Hybrid & Counting-only & Hybrid & Counting-only \\
\hline
\multicolumn{6}{@{}l}{\textbf{Water--iodine}} \\
Ideal & No pileup & 35 & 35, 55 & 35, 50 & 35, 50, 70 \\
Ideal & $3\times10^7$ & 35 & 35, 65 & 35, 55 & 35, 55, 70 \\
Ideal & $9\times10^7$ & 35 & 35, 65 & 35, 55 & 35, 55, 75 \\
Nonideal & No pileup & 65 & 20, 65 & 55, 70 & 20, 55, 70 \\
Nonideal & $3\times10^7$ & 70 & 20, 70 & 35, 65 & 20, 35, 65 \\
Nonideal & $9\times10^7$ & 30 & 35, 70 & 35, 65 & 20, 40, 70 \\
\hline
\multicolumn{6}{@{}l}{\textbf{Water--bone}} \\
Ideal & No pileup & 20 & 20, 50 & 20, 45 & 20, 45, 65 \\
Ideal & $3\times10^7$ & 25 & 25, 55 & 25, 50 & 25, 50, 65 \\
Ideal & $9\times10^7$ & 30 & 30, 55 & 30, 50 & 30, 50, 75 \\
Nonideal & No pileup & 20 & 20, 60 & 50, 70 & 20, 50, 65 \\
Nonideal & $3\times10^7$ & 20 & 20, 65 & 20, 65 & 20, 55, 70 \\
Nonideal & $9\times10^7$ & 25 & 25, 65 & 30, 65 & 25, 55, 70 \\
\hline
\multicolumn{6}{@{}l}{\textbf{Water--gadolinium}} \\
Ideal & No pileup & 50 & 50, 70 & 20, 50 & 20, 50, 70 \\
Ideal & $3\times10^7$ & 50 & 50, 75 & 30, 50 & 35, 50, 75 \\
Ideal & $9\times10^7$ & 50 & 55, 75 & 35, 50 & 40, 50, 80 \\
Nonideal & No pileup & 75 & 20, 75 & 50, 70 & 20, 50, 70 \\
Nonideal & $3\times10^7$ & 75 & 50, 75 & 50, 70 & 20, 50, 75 \\
Nonideal & $9\times10^7$ & 50 & 55, 75 & 55, 70 & 20, 55, 75 \\
\hline
\end{tabular}
\par
\endgroup
\end{minipage}
\par\medskip

\begingroup
\small\raggedright

\pdfbookmark[1]{References}{references}

\endgroup

\end{document}